\pdfoutput=1
  \documentclass[11pt]{article}
  \usepackage[margin=1in]{geometry}
  \usepackage{amsmath,amssymb,amsthm,mathtools}
  \usepackage{graphicx}
  \usepackage{booktabs,array}
  \usepackage{natbib}
  \usepackage{setspace}
  \usepackage{microtype}
  \usepackage{xcolor}
  \usepackage[colorlinks=true,linkcolor=blue!55!black,citecolor=blue!55!black,
              urlcolor=blue!55!black]{hyperref}
\newcolumntype{L}[1]{>{\raggedright\arraybackslash}p{#1}}
\usepackage{algorithm}
\usepackage{algpseudocode}

\newtheorem{theorem}{Theorem}
\newtheorem{proposition}[theorem]{Proposition}

\theoremstyle{definition}
\newtheorem{definition}[theorem]{Definition}

\DeclareMathOperator{\Var}{Var}

\DeclareMathOperator{\tr}{tr}

\newcommand{\R}{\mathbb{R}}
\newcommand{\E}{\mathbb{E}}
\newcommand{\Prob}{\mathbb{P}}
\newcommand{\sph}{\mathbb{S}^{p-1}}
\newcommand{\Ecal}{\mathcal{E}}
\newcommand{\Unif}{\mathrm{Unif}}
\newcommand{\dcov}{\mathrm{dCov}}
\newcommand{\ARL}{\mathrm{ARL}}
\newcommand{\Orth}{\mathrm{O}}   %
\newcommand{\suppsim}{\ref{sec:s-sim}}
\newcommand{\supptep}{\ref{sec:s-tep}}
\newcommand{\suppmetro}{\ref{sec:s-metro}}
\newcommand{\stabsignal}{\ref{tab:signal}}
\newcommand{\stabcost}{\ref{tab:cost}}
\newcommand{\stabbudget}{\ref{tab:budget}}
\newcommand{\stabtepmarginal}{\ref{tab:tepmarginal}}

\newcommand{\stabmetro}{\ref{tab:metro}}
\newcommand{\stabmetrocomp}{\ref{tab:metrocomp}}

\newcommand{\sfigtep}{\ref{fig:tep}}
\newcommand{\suppalpha}{\ref{sec:s-alpha}}
\newcommand{\supplimits}{\ref{sec:s-limits}}
\newcommand{\salgdesign}{\ref{alg:s-design}}

\newcommand{\proofinsupp}[1]{%
  \par\smallskip\noindent\textit{(Proof: Supplement~#1.)}\par\smallskip}

\title{\bf Energy-Distance Monitoring at Logarithmic Cost in the Reference Size}

\newcommand{\stmtFunding}{%
Xiaoming Huo is partially supported by a subcontract of NSF grant 2229876,
the A.\ Russell Chandler III Professorship at Georgia Institute of
Technology, an NIH-sponsored Georgia Clinical \& Translational Science
Alliance, and the Georgia Department of Transportation. Sherry Ni is supported by funding from Myers \& Stauffers.}

\newcommand{\stmtDisclosure}{%
The authors report no competing interests.}

\newcommand{\stmtAI}{%
OpenAI Codex (GPT-5, accessed August 2026) and Anthropic Claude Code (Claude
Fable 5.1, accessed September 2026) were used to inspect the repository,
assist with experiment and software implementation, cross-check mathematical
arguments and numerical results, verify references, and edit prose and
\LaTeX. The authors reviewed and verified the mathematical arguments, code,
computations, citations, and final manuscript and take full responsibility
for the work.}

\newcommand{\stmtCredit}{%
Both authors contributed to conceptualization, methodology, formal analysis,
software, validation, investigation, writing of the original draft, and
review and editing, and both approved the final manuscript.}

  \author{
  Sherry Ni\thanks{Corresponding author: \texttt{sni@kennesaw.edu}.}\\
  \small School of Data Science and Analytics\\
  \small Kennesaw State University, Kennesaw, Georgia, USA\\
  \small \texttt{sni@kennesaw.edu}\\
  \small ORCID \href{https://orcid.org/0000-0003-0634-0025}{0000-0003-0634-0025}
  \and
  Xiaoming Huo\\
  \small H.\ Milton Stewart School of Industrial and Systems Engineering\\
  \small Georgia Institute of Technology, Atlanta, Georgia, USA\\
  \small \texttt{huo@gatech.edu}\\
  \small ORCID \href{https://orcid.org/0000-0003-0101-1206}{0000-0003-0101-1206}
}

\date{}

  \newcommand{\companioncite}{\citep{companion}}

\theoremstyle{plain}
\newtheorem*{theorem*}{Theorem}
\newtheorem*{proposition*}{Proposition}
\newtheorem*{lemma*}{Lemma}
\theoremstyle{definition}
\newtheorem*{remark*}{Remark}
\newcommand{\mtdecomp}{Proposition~\ref{prop:decomp}}
\newcommand{\mtblind}{Theorem~\ref{thm:blind}}
\newcommand{\mtsignblind}{Proposition~\ref{prop:signblind}}
\newcommand{\mtunbiased}{Theorem~\ref{thm:unbiased}}
\newcommand{\mtvariance}{Theorem~\ref{thm:variance}}
\newcommand{\mtfloor}{Proposition~\ref{prop:floor}}
\newcommand{\mtnull}{Theorem~\ref{thm:null}}
\newcommand{\mtnullmoments}{Proposition~\ref{prop:nullmoments}}
\newcommand{\mtcache}{Proposition~\ref{prop:cache}}
\newcommand{\msecsim}{Section~\ref{sec:sim}}
\newcommand{\msecapp}{Section~\ref{sec:app}}
\newcommand{\msecnullcalib}{Section~\ref{sec:nullcalib}}
\newcommand{\msectepresults}{Section~\ref{sec:tepresults}}
\newcommand{\msecmetrodetect}{Section~\ref{sec:metrodetect}}

\newcommand{\msectepdiag}{Section~\ref{sec:tepdiag}}
\newcommand{\mfigpower}{Figure~\ref{fig:power}}
\newcommand{\mfigmon}{Figure~\ref{fig:monitoring}}
\newcommand{\mtabcomp}{Table~\ref{tab:competitors}}
\newcommand{\mtabmetrocost}{Table~\ref{tab:metrocost}}
\newcommand{\mtabvar}{Table~\ref{tab:varreduction}}
\newcommand{\msectheory}{Section~\ref{sec:theory}}
\newcommand{\msecwhichdesign}{Section~\ref{sec:whichdesign}}
\newcommand{\msecdecomp}{Section~\ref{sec:decomp}}
\newcommand{\msecvariance}{Section~\ref{sec:variance}}
\newcommand{\msecnull}{Section~\ref{sec:null}}

\begin{document}
  \maketitle

\begin{abstract}
Dependence changes can leave every sensor marginal unchanged, invisible to per-sensor monitoring and to Hotelling's $T^2$. Control charts based on the energy distance detect them, since the energy distance vanishes only when the distributions agree, but every existing version compares each new observation with every reference observation, so its cost per update grows at least linearly in the size of the Phase-I reference and a plant-scale reference is out of reach. We propose a version whose cost per update grows only logarithmically in the reference size: the energy distance is estimated along a small set of projection directions, each requiring only a sort, and the common orientation of the directions is randomized, which keeps the chart consistent against every change in the joint distribution whereas any fixed set of projections has faults it cannot detect. The control limit follows from the reference sample in closed form, so no in-control windows need be simulated, and a by-product is an inexpensive screening diagnostic that tells whether a fault is visible sensor by sensor. On Tennessee Eastman the chart reproduces the exact energy chart in $52$ dimensions; on MetroPT-3, with a million reference observations, it is $151$ times faster.
\end{abstract}

\noindent%

\section{Introduction}
\label{sec:intro}

A monitoring chart should respond to any change in the joint distribution of
a plant's sensors, but the standard charts respond only to restricted changes,
and the statistics that respond to all of them are too expensive to run at
plant scale. A plant carries $p$ correlated sensors sampled continuously. A Phase-I study
supplies an in-control reference of $m_0$ observations, and in Phase~II the
question at every step is whether the window of the $w$ most recent
observations still looks like that reference. The reference is a sample from a
distribution $F$ on $\R^p$, the current window is a sample from a distribution
$G$, and at every update the chart decides between
\[
  H_0:\ G=F
  \qquad\text{and}\qquad
  H_1:\ G\ne F ,
\]
with no restriction on how $G$ may differ from $F$. The standard answers, a
bank of per-sensor charts and Hotelling's $T^2$
\citep{chakraborti2001nonparametric,qiu2008distribution,li2020multivariate},
are fast and interpretable, but each tests a restricted alternative: a change in
some marginal, or a change in the mean. A coupling loosens, a controller
retunes, a mixing stage degrades: the joint distribution changes while every
sensor's own distribution stays exactly where it was, and neither chart can
respond. Such faults occur in practice; the three faults that the Tennessee
Eastman literature has long called hard are of this kind
(Section~\ref{sec:tep}). The energy distance \citep{szekely2004testing} does
detect them, because it is zero only when two distributions coincide, but its
natural estimator, \eqref{eq:energyhat} in Section~\ref{sec:problem}, uses
every pairwise distance between window and reference, so one update costs
$O(m_0wp)$, after a one-off $O(m_0^2p)$ for the reference term, and a
Phase-I calibration needs thousands of such updates. We want a chart that keeps this sensitivity to every alternative, at a
per-update cost that grows only logarithmically in $m_0$, with a control limit
that does not have to be simulated. Section~\ref{sec:problem} states these
requirements as the criteria by which the paper evaluates a chart.

Three families of existing methods each meet part of these requirements and
fail another part. Distribution-free
multivariate charts replace each observation by a spatial sign or a rank and
monitor location
\citep{qiu2001rank,zou2011multivariate,zou2012spatial,qiu2018perspectives};
their calibration needs no parametric model of the in-control law, but
Proposition~\ref{prop:signblind} shows that their expected statistic does not
move under any fault that preserves central symmetry, which includes every
dependence-only and every scale-only change. Omnibus change detectors are
consistent against every alternative. The energy distance itself has been
used as a Phase-II chart, in change-point form by
\citet{okhrin2017nonparametric} and against a fixed reference window by
\citet{guo2022two}, and the degenerate $U$-statistic monitors of
\citet{boniece2026sequential} include it; kernel maximum mean discrepancy
(MMD) \citep{gretton2012kernel,li2019scan} and graph edge counts
\citep{chen2017new,chu2019asymptotic} are of the same kind. All of them
compare the window with the reference through pairwise distances, so an
update grows at least linearly in $m_0$, per observation with incremental
updating \citep{guo2022two} and per window without; at plant scale they run on a
subsample, their limits are simulated, and for MMD a kernel bandwidth is
fixed before the fault is seen.
Projecting the energy statistic onto a fixed set of $n$ directions
\citep{huang2022statistically,yu2020optimal}, which replaces the Euclidean
norm in \eqref{eq:energyhat} by the surrogate norm \eqref{eq:surrogate} of
Section~\ref{sec:projstat}, makes it affordable, because
along one direction the statistic is a function of the order statistics and
costs $O(m\log m)$ for a sample of size $m$ \citep{huo2016fast,chaudhuri2019fast}. But a projected
statistic is zero whenever the $n$ projections of the two distributions
agree, however well the surrogate norm approximates the Euclidean one, so a
coordinate-aligned design, which is what a bank of per-sensor charts amounts
to, is \emph{blind} to every dependence-only change in the strict sense used
throughout: the population value of the statistic does not move, so the fault
is undetectable at any sample size. Every fixed set of directions has such an
alternative (Theorem~\ref{thm:blind}). Drawing the directions at random does
not by itself escape the theorem: a deployed chart draws them once and reuses
them at every update, so from then on they are a fixed set with a blind
alternative of its own. What removes the blind spot is to randomize the
orientation afresh, which is what the proposed chart does.

Our chart keeps the projected energy statistic and randomizes the orientation
of its directions, which removes the blind spot at no per-update cost. Offline, a base design $U$ of $n\ge p$ unit directions is chosen once to
minimize the rotational variance of the rotated estimator
(Section~\ref{sec:variance}), and
$R$ rotations of it, drawn uniformly at random (Haar-distributed), are
stored. In Phase~I the reference is projected
onto every stored direction and sorted. At each Phase-II update one stored
rotation is chosen at random, the window is projected onto its $n$ directions,
and the statistic, \eqref{eq:chartstat} in Section~\ref{sec:chart}, is the
average over those directions
of the univariate energy distance between the projected window and the
projected reference,
computed from the sorted values at a cost of $O\bigl(nw(p+\log m_0)\bigr)$.
The control limit comes from a permutation test when that is affordable and
otherwise from the first two moments of the null distribution, which depend
only on the reference. Section~\ref{sec:chart} states the procedure in full,
as a recipe a user can adopt, and Section~\ref{sec:details} supplies the
technical detail behind each step.

The chart is consistent against every alternative, its base design minimizes
the only variance that randomization adds, and its control limit follows from
the reference alone; Section~\ref{sec:theory} establishes these three
properties, one per principle, with proofs in the supplement.
\emph{Detectability}: no alternative should be
invisible at the population level. The projected statistic is exactly a sum of
univariate energy distances along its directions
(Proposition~\ref{prop:decomp}), so every fixed design has an
alternative it cannot see at any sample size, and so do the distribution-free
sign and rank charts; a Haar rotation restores unbiasedness for the Euclidean
energy distance and consistency against every alternative, and a cache of $R$
rotations keeps that guarantee up to a probability $(1-\beta)^R$, where
$\beta>0$ is the probability that a uniformly random direction carries a signal
against the fault.
\emph{Efficiency}: among unbiased rotated designs, the one with the smallest
rotational variance is preferred. That variance depends on the base design
only through a kernel energy, $\mathcal K(U)$ in Theorem~\ref{thm:variance},
which turns the choice of directions into a
minimum-energy problem with an explicit floor, attained by any orthonormal set
when $n\le p$. \emph{Calibration}: the control limit should follow from the
reference alone. The null distribution is a weighted $\chi^2$ mixture whose
first two moments are computable from the reference sample, so no in-control
windows need be simulated. A by-product of the decomposition is a screening
diagnostic, the sum of the per-sensor energy distances, that says in advance
whether a fault is visible sensor by sensor (Section~\ref{sec:screen}).
Together the results define the regime the chart is for: consistency against
every alternative, a reference too large for a quadratic setup, and a limit
that need not be simulated; Section~\ref{sec:recommend} says which simpler
chart is better outside it. Section~\ref{sec:sim} tests the results in
simulation and against nonparametric alternatives, and Sections~\ref{sec:tep}
and~\ref{sec:metro} are two case studies.

The remaining related work concerns the construction of direction sets
rather than monitoring. Energy-minimizing direction sets and certificates of their optimality are
developed in a companion paper
\companioncite; the present paper uses that work only through
Supplement Algorithm~\salgdesign\ and Proposition~\ref{prop:floor}. The
sliced-Wasserstein literature also places $n$ directions on the sphere
\citep{nguyen2024quasi,repulsive2025}, but for a different problem: there the
directions are integration nodes for approximating the sliced Wasserstein
distance, a spherical average of one-dimensional distances between two given
distributions, the criterion is the resulting integration error, and the
node sets are compared empirically. Here the directions define a monitoring
statistic, the criterion is the rotational variance of
Theorem~\ref{thm:variance}, which is available in closed form, and how well
the projected distance approximates the Euclidean one does not determine
what the chart detects (Section~\ref{sec:decomp}). For the statistical
background on energy statistics see \citet{szekely2023energy}.

\section{The proposed method}
\label{sec:remedy}

\subsection{Problem formulation}
\label{sec:problem}

Throughout the paper, $\sph=\{x\in\R^p:\|x\|=1\}$ denotes the unit sphere in
$\R^p$, equipped with normalized surface measure $\sigma$, and $\|\cdot\|$
denotes the Euclidean norm. The matrix $U=(u_1,\ldots,u_n)\in\R^{p\times n}$
collects $n$ unit-norm direction columns, $[n]=\{1,\ldots,n\}$, and $\Orth(p)$ (set upright
to distinguish it from the order symbol $O(\cdot)$) is the group of
$p\times p$ orthogonal matrices; a Haar rotation is a $Q\in \Orth(p)$
drawn from the uniform (Haar) probability measure on $\Orth(p)$. The symbol
$\theta\in\sph$ denotes a generic direction, $m$ a generic sample size, $m_0$
the size of the Phase-I reference sample, and $w$ the Phase-II window width;
$\E$ is expectation, $\overset{d}{=}$ is equality in distribution, and
$\xrightarrow{d}$ is convergence in distribution. For any fixed
$u\in\sph$ and $v$ drawn uniformly at random from $\sph$, define
$\kappa_p=\E_{v\sim\sigma}|u^\top v|=\Gamma(p/2)/\bigl(\sqrt{\pi}\,\Gamma((p+1)/2)\bigr)$;
by rotational invariance $\kappa_p$ does not depend on $u$, and $\kappa_1=1$,
$\kappa_2=2/\pi$, $\kappa_p\sim\sqrt{2/(\pi p)}$ as $p\to\infty$.

The chart tests, at every Phase-II update, whether the current window and the
Phase-I reference come from the same distribution. The process emits one
vector of $p$ sensor readings per sampling instant. A Phase-I study supplies a reference $x_1,\dots,x_{m_0}$, treated as an
independent sample from the in-control distribution $F$ on $\R^p$. In
Phase~II, at each update the window $y_1,\dots,y_w$ of the $w$ most recent
observations is treated as an independent sample from a distribution $G$;
throughout, the window is no longer than the reference, $w\le m_0$. The chart
computes a statistic $T$ from the window and the reference and
alarms when $T$ exceeds a control limit $h$. A fault is any departure of $G$
from $F$, so the hypotheses at each update are $H_0:G=F$ against
$H_1:G\ne F$, with $H_1$ unrestricted. Serial dependence within a window is
addressed in Section~\ref{sec:calib}.

The discrepancy the chart estimates is the energy distance, because it is
zero only when the two distributions coincide. For independent samples in
$\R^p$ from $F$ and $G$, the two-sample energy distance
\citep{szekely2004testing} is
\begin{equation}
\label{eq:energy}
  \Ecal(F,G) \;=\; 2\,\E\|X-Y\| - \E\|X-X'\| - \E\|Y-Y'\| ,
\end{equation}
with $X,X'\sim F$ and $Y,Y'\sim G$ independent. For distributions with
finite first moments $\Ecal(F,G)\ge0$, with equality if and only if $F=G$, so
a chart whose statistic estimates \eqref{eq:energy} has, in population, a
signal against every fault. Given the reference $x=(x_1,\dots,x_{m_0})$ and
a window $y=(y_1,\dots,y_w)$, the natural estimator of \eqref{eq:energy}
replaces each expectation by the corresponding sample mean,
\begin{equation}
\label{eq:energyhat}
  \widehat\Ecal(x,y)
  \;=\;
  \frac{2}{m_0w}\sum_{k=1}^{m_0}\sum_{\ell=1}^{w}\|x_k-y_\ell\|
  -\frac{1}{m_0^2}\sum_{k,k'=1}^{m_0}\|x_k-x_{k'}\|
  -\frac{1}{w^2}\sum_{\ell,\ell'=1}^{w}\|y_\ell-y_{\ell'}\| ,
\end{equation}
which is the statistic of the exact energy chart used as the benchmark
throughout. Its three
terms cost differently: the reference-only sum needs $m_0^2$ distances but is
computed once, at a one-off cost of $O(m_0^2p)$; the window-only sum costs
$O(w^2p)$ per update; and the cross term forms every pairwise distance
between the window and the reference, at $O(m_0wp)$ per update. Since
$w\le m_0$, the cost of an update is $O(m_0wp)$. We call the population quantity that a chart's
statistic estimates its \emph{signal}, and say the chart is \emph{blind} to
an alternative $G$ if its signal at $(F,G)$ equals its signal at $(F,F)$: no
sample size then separates in-control from out-of-control. In this sense
per-sensor charts are blind to every dependence-only fault and $T^2$ to every
fault that leaves the mean unchanged.

Four criteria, stated here once, are used to judge every chart in the paper.
\begin{itemize}
\item[(C1)] \emph{Consistency.} The chart is blind to no alternative: its
  signal at $(F,G)$ exceeds its signal at $(F,F)$ for every $G\ne F$ with
  finite first moments, so that the power of the associated test tends to one
  as the sample sizes grow.
\item[(C2)] \emph{Run-length performance.} With $\ARL_0$ and $\ARL_1$ the
  in-control and out-of-control average run lengths, the chart holds a target
  $\ARL_0$ and attains a small $\ARL_1$ on the faults of interest. In the
  simulations we also report the power of the corresponding fixed-level test.
\item[(C3)] \emph{Cost.} The cost of one Phase-II update as a function of
  $m_0$, $w$ and $p$, and the one-off setup cost. The exact estimator
  \eqref{eq:energyhat} costs $O(m_0wp)$ per update after a one-off
  $O(m_0^2p)$ for its reference term, and $O(m_0^2)$ per relabeling to
  calibrate by permutation;
  we require an update cost whose dependence on $m_0$, for fixed $w$ and $p$,
  is at most logarithmic.
\item[(C4)] \emph{Calibration.} The control limit $h$ attaining the target
  $\ARL_0$ is available from the reference sample alone, without simulating
  in-control windows, and with negligible calibration variance.
\end{itemize}
Section~\ref{sec:chart} states a chart designed to meet all four.
Section~\ref{sec:theory} establishes (C1) and (C4) and the efficiency of the
randomization, and the cost accounting of Section~\ref{sec:cache} settles
(C3); (C2) depends on the fault and is measured in the simulations and case
studies of Sections~\ref{sec:sim} to~\ref{sec:metro}.

\subsection{The chart}
\label{sec:chart}
\label{sec:summary}

The exact energy chart evaluates \eqref{eq:energyhat} between each window
and the reference and alarms when it exceeds a limit set by permutation. It
is the sliding-window chart of \citet{guo2022two}, and the change-point chart
of \citet{okhrin2017nonparametric} applies the same statistic to every split
of the recent history. The exact chart meets criteria (C1) and (C2) and is the benchmark of
Sections~\ref{sec:sim} to~\ref{sec:metro}. It fails (C3) and (C4): every
update forms $m_0w$ distances between the window and the reference and $w^2$
within the window, so it costs $O(m_0wp)$, or $O(m_0p)$ per observation when
the window slides by one and only the distances of the entering and leaving
observations are updated \citep{guo2022two}; the reference term is a one-off
$O(m_0^2p)$; and its limit needs $B$ permutation relabelings of the pooled
sample, each at cost $O(m_0^2)$ once the pooled distances are stored.

The proposed chart estimates the same energy distance \eqref{eq:energy}
along $n$ projection directions rather than in $\R^p$, with the common
orientation of the directions chosen at random from a stored cache of
rotations. Given a matrix $V=(v_1,\dots,v_n)$ of unit directions, a reference
sample $x$ of size $m_0$ and a window $y$ of size $w$, the statistic is
\begin{equation}
\label{eq:chartstat}
  \widehat\Ecal_V(x,y)
  \;=\;
  \frac{1}{n\kappa_p}\sum_{i=1}^{n}
  \widehat\Ecal_1\bigl(v_i^\top x,\ v_i^\top y\bigr),
\end{equation}
where, for scalar samples $s_1,\dots,s_{m_0}$ and $t_1,\dots,t_w$,
\[
  \widehat\Ecal_1(s,t)
  \;=\;
  \frac{2}{m_0w}\sum_{k,\ell}|s_k-t_\ell|
  -\frac{1}{m_0^2}\sum_{k,k'}|s_k-s_{k'}|
  -\frac{1}{w^2}\sum_{\ell,\ell'}|t_\ell-t_{\ell'}|
\]
is the univariate energy statistic, the one-dimensional case of
\eqref{eq:energyhat}. Each of the three sums is a function of the sorted
samples and costs $O\bigl((m_0+w)\log(m_0+w)\bigr)$
(Section~\ref{sec:projstat}); the reference-only sum is computed once. The
scaling $1/(n\kappa_p)$ makes $\widehat\Ecal_V$ unbiased, over the random
orientation, for the Euclidean statistic \eqref{eq:energyhat}
(Theorem~\ref{thm:unbiased}), so \eqref{eq:chartstat} estimates
\eqref{eq:energy} at the cost of $n$ sorts instead of $m_0w$ distances.
Algorithm~\ref{alg:chart} gives the complete chart, and
Table~\ref{tab:tuning} lists its tuning parameters with the values used in
this paper.

\begin{algorithm}[t]
\caption{The rotated projected energy chart}
\label{alg:chart}
\begin{algorithmic}[1]
\Require reference $x_1,\dots,x_{m_0}\in\R^p$; window width $w$; target
  $\ARL_0$; design size $n\ge p$; cache size $R$; calibration mode
  (permutation with $B$ relabelings, or closed form with subsample size $M$)
\Statex \textbf{Offline, once per $(p,n)$.}
\State Obtain the base design $U\in\R^{p\times n}$ from
  Supplement Algorithm~\salgdesign, or take $U$ orthonormal if $n=p$
  (Section~\ref{sec:whichdesign}).
\State Draw $R$ independent Haar rotations $Q_1,\dots,Q_R\in \Orth(p)$ and store
  $V_r=Q_rU$, $r=1,\dots,R$ (Section~\ref{sec:design}).
\Statex \textbf{Phase I.}
\State For every $r$ and $i$, project the reference onto $v_{r,i}=Q_ru_i$,
  sort the $m_0$ values, and store the sorted values with their prefix sums;
  evaluate the reference-only sum of \eqref{eq:chartstat} for each direction
  (Section~\ref{sec:cache}).
\State Set the control limit $h$ (Section~\ref{sec:calib}):
  \Statex \hspace{\algorithmicindent} \emph{Permutation:} pool the reference
    with an in-control block of width $w$, relabel $B$ times, recompute
    \eqref{eq:chartstat} on the sorted pooled projections, and take $h$ as the
    $(1-1/\ARL_0)$ quantile of the $B$ values.
  \Statex \hspace{\algorithmicindent} \emph{Closed form:} compute the mean
    $\mu$ of the null limit from the sorted reference and its variance
    $\varsigma^2$ from a reference subsample of size $M$
    (Proposition~\ref{prop:nullmoments}); fit a Gamma distribution with these
    moments to $\frac{m_0w}{m_0+w}\widehat\Ecal_V$ and take $h$ as its
    $(1-1/\ARL_0)$ quantile.
\Statex \textbf{Phase II, at each update.}
\State Draw $r$ uniformly from $\{1,\dots,R\}$; project the current window
  onto $v_{r,1},\dots,v_{r,n}$ and sort each set of $w$ values.
\State Merge each sorted window against the corresponding sorted reference to
  evaluate $T=\widehat\Ecal_{V_r}(x,y)$ at cost $O\bigl(nw(p+\log m_0)\bigr)$.
\State Alarm if $T>h$.
\end{algorithmic}
\end{algorithm}

\begin{table}[t]
\centering
\small
\caption{Tuning parameters of Algorithm~\ref{alg:chart}, how to choose them,
and the values used in this paper.}
\label{tab:tuning}
\begin{tabular}{L{0.21\textwidth}L{0.145\textwidth}L{0.555\textwidth}}
\toprule
parameter & used here & how to choose \\
\midrule
$n$, number of directions & $24$, $64$, $32$ at $p=30$, $52$, $15$
  & $n\ge p$; the rotational variance (Theorem~\ref{thm:variance}) falls with $n$ and the
    update cost grows linearly in $n$ \\
$R$, cached rotations & $8$
  & blindness probability at most $(1-\beta)^R$
    (Proposition~\ref{prop:cache}); Phase-I memory grows linearly in $R$ \\
$w$, window width & $100$--$200$; sweeps $50$--$400$
  & set by the application; larger $w$ sharpens a consistent chart
    (Section~\ref{sec:app}) \\
$\ARL_0$, target & $50$ & set by the application \\
calibration mode & both
  & permutation if affordable; closed form for streaming; empirical under
    serial dependence \\
$B$, relabelings & $199$ & permutation mode only \\
$M$, subsample size & $1000$ & closed-form mode only; the second moment costs
    $O(M^2n)$ \\
\bottomrule
\end{tabular}
\end{table}

\subsection{Technical details}
\label{sec:details}

\subsubsection{Computing the statistic along a direction}
\label{sec:projstat}

The projected statistic replaces the Euclidean norm in \eqref{eq:energy} and
\eqref{eq:energyhat} by a sum of absolute projections. Fix $n$ unit directions
$u_1,\dots,u_n\in\R^p$, write $U=[u_1\ \cdots\ u_n]\in\R^{p\times n}$, and
for a constant $C>0$ define the surrogate norm
\begin{equation}
\label{eq:surrogate}
  \|v\|_U \;=\; C \sum_{i=1}^{n} |u_i^\top v|
\end{equation}
\citep{huang2022statistically,yu2020optimal}. Let $\Ecal_U$ denote the energy
distance computed with $\|\cdot\|_U$ in place of $\|\cdot\|$. Since
$\|x-y\|_U=C\sum_{i=1}^n|u_i^\top x-u_i^\top y|$, every pairwise distance the
statistic requires is a sum of absolute differences between scalar
projections, and the statistic itself is the sum over directions of the
univariate statistics, as in \eqref{eq:chartstat} with $C=1/(n\kappa_p)$
(Proposition~\ref{prop:decomp} makes this exact).

Sorting makes each direction an $O(m\log m)$ computation. If $z_1,\dots,z_m$
are the $m$ projected observations along one direction, with order statistics
$z_{(1)}\le\cdots\le z_{(m)}$, then
\begin{equation}
\label{eq:sortid}
  \sum_{k,\ell}|z_k-z_\ell| = 2\sum_{r=1}^{m}(2r-m-1)\,z_{(r)} .
\end{equation}
The cross term of \eqref{eq:chartstat} is the same identity applied to the
pooled sample, minus the two within-sample terms. Projecting $m$ observations
onto $n$ directions costs $O(nmp)$, so the statistic costs
$O\bigl(nm(p+\log m)\bigr)$ in total, against $O(m^2p)$ for the exact
multivariate statistic \eqref{eq:energyhat}, and no pairwise distance in
$\R^p$ is formed.

Cauchy's formula fixes the scaling. For any $v\in\R^p$,
\begin{equation}
\label{eq:cauchy}
  \int_{\sph}\bigl|u^\top v\bigr|\,d\sigma(u) = \kappa_p\|v\|,
\end{equation}
so the average of $|u^\top v|$ over all directions recovers $\|v\|$ up to
the constant $\kappa_p$. Existing projection methods read \eqref{eq:cauchy}
as a cubature problem; Section~\ref{sec:decomp} shows that norm approximation
is not the criterion that governs what the statistic can detect.

\subsubsection{The randomly rotated design}
\label{sec:design}

The design is a fixed set of directions whose orientation is randomized by a
Haar rotation.

\begin{definition}[Randomly rotated design]
\label{def:rotated}
Let $U=(u_1,\ldots,u_n)\in\R^{p\times n}$ be a fixed collection of unit
directions, $\|u_i\|=1$, and let
$Q\sim\mathrm{Haar}(\Orth(p))$ be drawn from the uniform probability measure on
the orthogonal group $\Orth(p)$. The matrix
\[
  QU=(Qu_1,\ldots,Qu_n)
\]
applies the same random orthogonal transformation to all directions in $U$,
so the pairwise angles among the directions are preserved while the overall
orientation of the design is randomized. For $v\in\R^p$, define the
corresponding surrogate norm by
\[
  \|v\|_{QU}
  =
  \frac{1}{n\kappa_p}
  \sum_{i=1}^n
  \bigl|(Qu_i)^\top v\bigr|.
\]
The normalization makes $\E_Q\|v\|_{QU}=\|v\|$ for every fixed $v$, since
each $Qu_i$ is uniformly distributed on $\sph$ under Haar rotation
(Theorem~\ref{thm:unbiased}). Averaging $\Ecal_{Q_rU}$ over
$n_{\mathrm{rot}}$ independent Haar draws $Q_1,\ldots,Q_{n_{\mathrm{rot}}}$
gives the rotated energy estimator
$\overline{\Ecal}_{U}=n_{\mathrm{rot}}^{-1}\sum_{r}\Ecal_{Q_rU}$.
\end{definition}

The definition fixes the scaling by unbiasedness, preserves the geometry of
the design under rotation, and needs only one rotation for consistency. The
scaling $C=1/(n\kappa_p)$ makes the rotated surrogate unbiased for the
Euclidean norm by \eqref{eq:cauchy}, and unbiasedness is what turns the
choice of $U$ into a variance problem (Section~\ref{sec:whichdesign}). The rotation
preserves the pairwise geometry of the design, since
$(Qu_i)^\top(Qu_j)=u_i^\top u_j$, while removing any fixed orientation, which
is what removes the blind spots (Theorem~\ref{thm:unbiased}). One rotation
already gives consistency; averaging over more reduces the orientation
variability at proportional cost, and Algorithm~\ref{alg:chart} uses one per
update, drawn from a cache (Section~\ref{sec:cache}).

\subsubsection{Computing the base design}
\label{sec:whichdesign}

The base design $U$ minimizes the rotational variance of the surrogate. Since
the rotated surrogate is unbiased, its rotational mean squared error equals its
rotational variance, and Theorem~\ref{thm:variance} shows that this variance
depends on $U$ only through the kernel energy
$\mathcal K(U)=\sum_{i\ne j}\Phi(u_i^\top u_j)$ and not on the vector being
projected, where
$\Phi(r)=\tfrac{2}{\pi p}\bigl(\sqrt{1-r^2}+r\arcsin r\bigr)$ is the expected
product $\E_\theta\bigl[|a^\top\theta|\,|b^\top\theta|\bigr]$ of the
projections of two unit vectors with $a^\top b=r$ onto a uniformly random
direction $\theta$. The criterion
therefore involves no prespecified fault direction and is optimized offline,
once.

The rule $n\ge p$, with $n>p$ for the design to matter, follows from the floor
on that energy. Proposition~\ref{prop:floor}
shows that when $n\le p$ any orthonormal set attains the lower bound, so no
optimization is needed, but no design gains anything over i.i.d.\
directions in high dimension either; when $n>p$ the bound is unattainable and $U$ is
found numerically.

Supplement Algorithm~\salgdesign\ minimizes $\mathcal K(U)$ by Riemannian gradient
descent on the product of spheres $(\sph)^n$. The gradient is available in
closed form, $\partial\mathcal K/\partial u_k = 2\sum_{j\ne k}\Phi'(u_k^\top u_j)\,u_j$
with $\Phi'(r)=\tfrac{2}{\pi p}\arcsin r$,
where the factor of two arises because both ordered pairs $(k,j)$ and $(j,k)$
appear in $\mathcal K(U)$. Each iteration projects the gradient onto the
tangent space of $(\sph)^n$, takes a step, and renormalizes each column, at
$O(n^2p)$ operations. We use $L=8$ random initializations, at most $N_{\mathrm{it}}=4000$
iterations each, initial step size $\eta_0=0.5$, and keep the candidate with
the smallest $\mathcal K(U)$. The computation is performed once, offline, and
does not enter the per-update cost. The budget $n$ is chosen from
the rotational variance and its floor (Theorem~\ref{thm:variance} and
Proposition~\ref{prop:floor}); certified optimal
constructions for particular $(p,n)$ are developed separately \companioncite.
The energy $\mathcal K(U)$ belongs to the spherical energies of
\citet{bilyk2022optimal}; the classical zonotope route to a direction set
\citep{betke1983estimating,bourgain1989approximation,bourgain1993approximating}
optimizes norm approximation instead, which by Section~\ref{sec:decomp} is
not what governs detection.

The designed directions reduce the rotational variance by one to three orders
of magnitude over i.i.d.\ directions at the same budget. Table~\ref{tab:varreduction}
reports factors of $13.9$ to $878$ in the settings shown, largest in low
dimension; at the $p=52$, $n=64$ configuration of Section~\ref{sec:tep},
Theorem~\ref{thm:variance} gives a factor of $8.3$, and Section~\ref{sec:tepresults}
examines whether it translates into monitoring performance.

\begin{table}[t]
\centering
\caption{Rotational variance $\Var_Q(\|v\|_{QU})$ from Theorem~\ref{thm:variance} for the design returned by Supplement Algorithm~\salgdesign, compared with the i.i.d.\ Monte Carlo variance (Supplement~\ref{sec:s-mc}) at the same projection budget $n$.}
\label{tab:varreduction}
\begin{tabular}{rrrrr}
\toprule
$p$ & $n$ & design & i.i.d. & reduction \\
\midrule
$2$ & $8$  & $3.33\times10^{-5}$ & $2.92\times10^{-2}$ & $878\times$ \\
$3$ & $8$  & $9.50\times10^{-4}$ & $4.17\times10^{-2}$ & $43.9\times$ \\
$3$ & $12$ & $2.89\times10^{-4}$ & $2.78\times10^{-2}$ & $96.2\times$ \\
$4$ & $12$ & $8.97\times10^{-4}$ & $3.23\times10^{-2}$ & $36.1\times$ \\
$5$ & $15$ & $1.06\times10^{-3}$ & $2.82\times10^{-2}$ & $26.5\times$ \\
$8$ & $24$ & $1.43\times10^{-3}$ & $1.98\times10^{-2}$ & $13.9\times$ \\
\bottomrule
\end{tabular}
\end{table}

\subsubsection{Calibration}
\label{sec:calib}

The control limit is set by permutation when the application affords it, and
from the null law of Theorem~\ref{thm:null} otherwise.

Permutation is exact and inexpensive when conditioned on the rotation. Stack
the reference and an in-control window into one pooled sample of size
$m=m_0+w$, each observation tagged as reference or window. A relabeling
reshuffles the tags, so a random subset of $m_0$ pooled points plays the
reference and the remaining $w$ play the window, and the statistic is
recomputed on that split. Under the null the two samples share a
distribution, so every relabeling is equally likely, and the $B$ recomputed
values trace the null distribution of the chart statistic; the control limit
is their $(1-1/\ARL_0)$ quantile. Draw $Q$ once, or once per cached rotation when the cache is used, and
project and sort the pooled sample once, at $O\bigl(nm(p+\log m)\bigr)$. A relabeling moves no
point, so the sorted order is unchanged and each relabeling costs $O(nm)$
through \eqref{eq:sortid} with no re-sorting; $B$ permutations therefore cost
$O\bigl(nm(p+\log m)+Bnm\bigr)$ rather than $O(m^2p+Bm^2)$ for the exact
statistic. Conditioning on $Q$ is legitimate, since the null limit of
Theorem~\ref{thm:null} holds conditionally on the rotation, and the
randomization over $Q$ still removes blind spots unconditionally.

A fixed limit comes from the first two moments of the null law. A streaming
chart cannot re-permute at every step, and simulating in-control windows is
both expensive and noisy: in our experiments the realized $\ARL_0$
scattered over $41$--$70$ against a target of $50$. Theorem~\ref{thm:null}
gives the null law as the weighted mixture $\sum_j\lambda_jZ_j^2$ and
Proposition~\ref{prop:nullmoments} its first two moments from the reference
alone; we fit a Gamma distribution to them. The mean costs one sort; the
second moment uses the centered kernel matrix $K$ of Section~\ref{sec:null}
on a reference subsample of size $M$, in the $U$-statistic form
$4\bigl(\|K\|_F^2-\sum_kK_{kk}^2\bigr)/(M(M-1))$ with $\|\cdot\|_F$ the
Frobenius norm, since the plug-in
$4\|K\|_F^2/M^2$ inflates the variance by $O(1/M)$ (Supplement~\suppsim).
Section~\ref{sec:nullcalib} measures the result: no detectable calibration
variance, at a stable and correctable bias.

The null law assumes independence within a window. On a serially dependent
stream a window of $w$ observations carries fewer than $w$ effective ones, and
the theory-based limits are optimistic (Section~\ref{sec:tepresults}). Thin the
series until the dependence is negligible, or calibrate empirically, which
remains valid because the in-control windows carry the same dependence as the
monitored ones.

\subsubsection{The rotation cache and the cost of an update}
\label{sec:cache}
\label{sec:streaming}

Rotations are drawn once and stored, because a fresh rotation at every
update would force a complete re-sort of the reference projections at
$O(nm_0\log m_0)$, which on Tennessee Eastman (Section~\ref{sec:tepresults}) makes the
rotated chart slower than the exact chart it replaces. The chart draws $R$ Haar
rotations offline, projects and sorts the reference along all $nR$ directions
once, and at each update selects one of the $R$ rotations uniformly at random.
Proposition~\ref{prop:cache} bounds the probability that all $R$ cached
rotations are blind to a given alternative by $(1-\beta)^R$, where $\beta>0$
is the probability that a uniformly random direction carries a signal against
that alternative, while the per-update cost remains that of a fixed design; the price is that the
estimator is unbiased for the average over the $R$ realized rotations rather
than for the Haar average, and $R=1$ recovers a fixed, randomly chosen
design.

An update costs $O\bigl(nw(p+\log m_0)\bigr)$. The reference-only terms of
\eqref{eq:chartstat} depend only on the reference and the design,
so they are computed once. With the $n$ reference projections sorted and their
prefix sums cached, each window of width $w$ is projected, sorted, and merged
against the reference at $O\bigl(nw(p+\log m_0)\bigr)$, versus $O(m_0wp)$ for
the exact Euclidean statistic \eqref{eq:energyhat}. If the rotation is instead refreshed every
$\tau$ updates, the refresh amortizes to $O(nm_0\log m_0/\tau)$ per update,
so the saving survives only when $\tau$ grows at least like $m_0/w$.
Table~\ref{tab:complexity} collects the costs, which settle criterion (C3).

The cost accounting supports three claims. First, among
the charts in this paper that are consistent against every alternative and
use the full reference, namely the proposed chart, the exact energy chart, the
full-reference kernel MMD and the graph edge count, the proposed chart is the
only one whose
update cost grows logarithmically in $m_0$; the others grow linearly in $m_0$, per observation with
incremental updating or per window without, and we know of no published
consistent chart that uses the full reference at sublinear cost. Second, any
chart must read the window, at a cost of order at least $wp$, so the update
cost
$O\bigl(nw(p+\log m_0)\bigr)$ is within a factor $n(1+\log m_0/p)$ of a floor
that no chart can beat; we do not claim optimality within that factor.
Third, along each direction the cost is that of a sort, and no pairwise
distance is formed. Sign and rank charts are cheaper still, because they
never revisit the reference, but Proposition~\ref{prop:signblind} shows that
they are blind to every symmetric fault.

\begin{table}[t]
\centering
\caption{Cost of the operations discussed. Here $m$ is a sample size, $m_0$ a
reference size, $w$ a window width, $n$ the number of directions, $p$ the
dimension, and $B$ the number of permutations.}
\label{tab:complexity}
\footnotesize
\begin{tabular}{llll}
\toprule
Operation & Euclidean & Projected & Reference \\
\midrule
Two-sample energy statistic & $O(m^2p)$ & $O(nm(p+\log m))$ & \S\ref{sec:projstat} \\
Permutation test, $B$ permutations & $O(m^2p+Bm^2)$ & $O(nm(p+\log m)+Bnm)$ & \S\ref{sec:calib} \\
One streaming chart update & $O(m_0wp)$ & $O(nw(p+\log m_0))$ & \S\ref{sec:streaming} \\
\ \ \ + rotation refresh & --- & $O(nm_0\log m_0)$ & \\
\midrule
Design by energy minimization & \multicolumn{2}{l}{$O(n^2p)$ per step} & Supp.\ Alg.~\salgdesign\ \\
\bottomrule
\end{tabular}
\end{table}

\subsection{Recommendations for practice}
\label{sec:recommend}

The chart is for the case in which all three of the following hold:
consistency against every alternative is required, the Phase-I reference is
too large for an $O(m_0^2)$ setup or an $O(m_0w)$ update, and a control limit
that needs no simulation is wanted. When one of them does not hold, a simpler
chart is better: Hotelling's $T^2$ for a fault that acts through a mean shift,
the anti-rank statistic for a scale change in a few sensors, and a
Gaussian-kernel MMD for a dependence fault with a reference small enough to
be used in full (Section~\ref{sec:competitors}). In use we recommend the following.
\begin{itemize}
\item Screen first. Compute the ratio \eqref{eq:screen} for each
  fault of interest; a ratio near one means per-sensor monitoring cannot see
  the fault and this chart is needed.
\item Randomize the design and cache the rotations. A fixed direction set has
  a fault it cannot see; $R$ cached rotations reduce that to a probability of
  at most $(1-\beta)^R$ at no per-update cost.
\item Calibrate by permutation when it is affordable, since it cancels a
  dispersion change that a fixed limit does not; otherwise use the closed-form
  limit, and calibrate empirically when windows are serially dependent.
\item With a fixed limit, run two or three window widths. A chart with a
  signal drives $\ARL_1$ toward one as $w$ grows; a blind chart plateaus.
\item When power is the only criterion, compare against a subsampled kernel
  MMD, and settle the calibration schedule before choosing the statistic
  (Section~\ref{sec:metrocomp}).
\end{itemize}

\section{Theoretical results}
\label{sec:theory}
\label{sec:cansee}

The chart meets three principles, one for each aspect of the procedure, and
each subsection below states its principle before the results that establish
it; Table~\ref{tab:principles} is the summary. The cost criterion (C3) is an
algorithmic fact settled by \eqref{eq:sortid} and Table~\ref{tab:complexity}.
Proofs are in the supplement.

\begin{table}[t]
\centering
\small
\caption{Aspects of the chart, the principle each is judged by, and the
results of this section that address it.}
\label{tab:principles}
\begin{tabular}{L{3.4cm}L{5.6cm}L{5.2cm}}
\toprule
aspect & principle & results \\
\midrule
Detectability of the projected statistic (C1)
  & The population signal is positive for every $G\ne F$: no fixed alternative
    is invisible.
  & Proposition~\ref{prop:decomp}, Theorem~\ref{thm:blind},
    Proposition~\ref{prop:signblind}, Theorem~\ref{thm:unbiased},
    Proposition~\ref{prop:cache} \\
\addlinespace
Efficiency of the randomization
  & Among designs unbiased for the Euclidean energy distance, the rotational
    variance is minimal.
  & Theorem~\ref{thm:variance}, Proposition~\ref{prop:floor} \\
\addlinespace
Calibration of the control limit (C4)
  & The limit attaining the target $\ARL_0$ follows from the reference sample
    alone.
  & Theorem~\ref{thm:null}, Proposition~\ref{prop:nullmoments} \\
\bottomrule
\end{tabular}
\end{table}

\subsection{Detectability: what a design can see}
\label{sec:decomp}
\label{sec:blind}
\label{sec:rotated}
\label{sec:cachetheory}

A monitoring statistic should have a signal against every alternative: its population value under $(F,G)$ should exceed its value under
$(F,F)$ whenever $G\ne F$, so that no fault is undetectable by construction.
The results below say which alternatives a projected statistic can see, show
that every fixed design and every sign or rank chart fails the principle, and
show that a random rotation meets it and a cache of rotations keeps it.

\begin{proposition}[Exact decomposition]
\label{prop:decomp}
Let $\|v\|_U=C\sum_i|u_i^\top v|$ and let $\Ecal_U$ denote the energy distance
\eqref{eq:energy} computed with $\|\cdot\|_U$ in place of $\|\cdot\|$. Then for
all $F,G$ with finite first moments,
\begin{equation}
\label{eq:decomp}
  \Ecal_U(F,G) \;=\; C\sum_{i=1}^n \Ecal_1\bigl(u_i^\top X,\ u_i^\top Y\bigr),
\end{equation}
where $\Ecal_1$ is the univariate energy distance. In particular
$\Ecal_U(F,G)\ge0$, and $\Ecal_U(F,G)=0$ if and only if $u_i^\top X$ and
$u_i^\top Y$ are equal in distribution for every $i=1,\dots,n$. The same
identity holds for distance covariance (Supplement~\ref{sec:s-decomp}).
\end{proposition}

\proofinsupp{\ref{sec:s-decomp}}

The statistic therefore detects a change if and only if some projected
marginal changes, and how closely $\|\cdot\|_U$ approximates $\|\cdot\|$ plays
no role. A distribution is characterized by its projections onto all
directions (Cram\'er--Wold), but for $p\ge2$ never by a finite fixed set of
them.

\label{sec:screen}%
The decomposition also says whether a fault is visible in the sensor
marginals at all. For the coordinate design $u_i=e_i$, $i=1,\dots,p$, with
$e_i$ the $i$th standard basis vector, which is what a bank of per-sensor
charts amounts to, \eqref{eq:decomp} with $C=1$ gives
\begin{equation}
\label{eq:screen}
  \Ecal_U(F,G) = \sum_{i=1}^{p}\Ecal_1(X_i,Y_i),
\end{equation}
the sum of the univariate energy distances across the $p$ sensor marginals,
where $X_i$ and $Y_i$ are the $i$th coordinates of $X\sim F$ and $Y\sim G$.
It is zero if and only if every marginal is unchanged, so it is exactly the
population signal available to any procedure that monitors sensors
separately, and by \eqref{eq:sortid} it costs $O(pm\log m)$.

The \emph{screening diagnostic} is the ratio of $\sum_i\Ecal_1$ between
reference and faulted data to its value between two disjoint in-control
samples of the same sizes. A ratio near one means that the marginal change
is small relative to in-control sampling variation, so per-sensor monitoring
has little to detect and a joint-distribution chart is warranted; a
substantially larger ratio means a fault that is visible in the marginals,
though not that a particular marginal chart will find it efficiently. We fix
no universal threshold; in the two applications of this paper the ratio is
either at most $2.6$ or at least $27$ (Sections~\ref{sec:tepdiag}
and~\ref{sec:metro}, Supplement Table~\stabtepmarginal).

\begin{theorem}[Blind spots]
\label{thm:blind}
Let $p\ge2$, $n\ge1$, and let $u_1,\dots,u_n\in\sph$ be arbitrary.
For each $i\in[n]$, choose $z_i\in\R^p\setminus\{ \mathbf{0}\}$ such that
$u_i^\top z_i=0$, and set
\[
  F = \Unif\Bigl\{\textstyle\sum_{i\in S} z_i \;:\; S\subseteq[n],\ |S| \text{ even}\Bigr\},
  \qquad
  G = \Unif\Bigl\{\textstyle\sum_{i\in S} z_i \;:\; S\subseteq[n],\ |S| \text{ odd}\Bigr\},
\]
where $\Unif\{\cdot\}$ denotes the uniform distribution on the listed
points, each a distribution on $2^{n-1}$ atoms counted with multiplicity.
If $X\sim F$ and $Y\sim G$, then $u_i^\top X \overset{d}{=} u_i^\top Y$ for
every $i\in[n]$. Hence $\Ecal_U(F,G)=0$ for every scaling $C$, whereas
$F\neq G$ and $\Ecal(F,G)>0$.
\end{theorem}

\proofinsupp{\ref{sec:s-blind}}

The blind pair for $p=n=2$ and the coordinate directions is the classical
$F=\Unif\{(0,0),(1,1)\}$, $G=\Unif\{(0,1),(1,0)\}$, with identical marginals
and $\Ecal(F,G)=2-\sqrt2$. The limitation extends to the distribution-free
charts that replace each observation by a sign or a rank.

\begin{proposition}[Sign and rank charts are blind to symmetric faults]
\label{prop:signblind}
Write $S(v)=v/\|v\|$ for $v\ne0$ and $S(0)=0$. Let $\mu\in\R^p$ and let
$A\in\R^{p\times p}$ be fixed. If $X-\mu$ is centrally symmetric, meaning
$X-\mu\overset{d}{=}-(X-\mu)$, then $\E\,S\bigl(A(X-\mu)\bigr)=0$. If
moreover $X$ and $X'$ are independent and $X-\mu$, $X'-\mu$ are both
centrally symmetric, then $\E\,S(X-X')=0$. Consequently, if a chart's statistic
is any function of a running mean of spatial signs, or of spatial ranks taken
against such a reference, then its population value is the same in control and
out of it under \emph{every} fault that preserves central symmetry about $\mu$.
A change of the dependence structure alone is such a fault, and so is a change
of scale alone.
\end{proposition}

\proofinsupp{\ref{sec:s-signblind}}

The proposition covers the spatial-sign chart of \citet{zou2011multivariate},
the spatial-rank chart of \citet{zou2012spatial}, and the change-point
procedure of \citet{holland2014control}, for any fixed standardization
matrix $A$. It concerns the population mean of the statistic: such a chart
can still alarm because a fault inflates the sampling variability of its
statistic, an effect Section~\ref{sec:app} measures.

Randomizing the orientation of the design restores the principle.

\begin{theorem}[Unbiasedness and consistency]
\label{thm:unbiased}
For every $v\in\R^p$, $\E_Q\|v\|_{QU}=\|v\|$.
Consequently, for all distributions $F$ and $G$ with finite first moments,
$\E_Q\,\Ecal_{QU}(F,G)=\Ecal(F,G)$, and if $F\ne G$ then
$\Prob_Q\{\Ecal_{QU}(F,G)>0\}>0$. Moreover, the average of
$\Ecal_{Q_rU}(F,G)$ over $n_{\mathrm{rot}}$ independent Haar rotations
converges almost surely to $\Ecal(F,G)>0$ as $n_{\mathrm{rot}}\to\infty$.
\end{theorem}

\proofinsupp{\ref{sec:s-unbiased}}

The guarantee survives the use of a stored rotation, as in
Algorithm~\ref{alg:chart}, up to a probability that decays geometrically in
the cache size $R$.

\begin{proposition}[Rotation cache]
\label{prop:cache}
Let $F\ne G$ have finite first moments and let
$g(\theta)=\Ecal_1(\theta^\top X, \theta^\top Y)$ be the signal along the
direction $\theta\in\sph$; let $\beta=\sigma(\{g>0\})$, which is strictly
positive by the argument in Theorem~\ref{thm:unbiased}. Fix a design $U$ and draw $R$ independent Haar
rotations $Q_1,\dots,Q_R$; at each use one of them is chosen uniformly at
random. Then
\[
  \Prob\bigl(\Ecal_{Q_rU}(F,G)=0 \ \text{for all } r=1,\dots,R\bigr)
  \;\le\; (1-\beta)^R .
\]
The per-use cost is exactly that of a fixed design; only the one-off setup and
the memory are multiplied by $R$.
\end{proposition}

\proofinsupp{\ref{sec:s-cache}}

\subsection{Efficiency: the variance identity and the design criterion}
\label{sec:variance}

Every rotated design is unbiased for the Euclidean energy distance
(Theorem~\ref{thm:unbiased}), so designs should be compared by the variance
that the random orientation adds, and the preferred base design is the one
with the smallest rotational variance at a given budget $n$. The
variance identity gives that variance in closed form, and the floor says how
small it can be.

\begin{theorem}[Variance identity]
\label{thm:variance}
Let $a,b\in\sph$ with $r=a^\top b$, and define
\[
  \Phi(r) = \E_{\theta\sim\sigma}\bigl[|a^\top\theta|\,|b^\top\theta|\bigr].
\]
Then
\begin{equation}
\label{eq:phi}
  \Phi(r) = \frac{2}{\pi p} \Bigl(\sqrt{1-r^2}+r\arcsin r\Bigr),
  \qquad
  \Phi'(r) = \frac{2}{\pi p}\arcsin r,
\end{equation}
$\Phi$ is even and positive definite on $\sph$, and $\Phi(1)=1/p$. For every
unit vector $v$,
\begin{equation}
\label{eq:var}
  \Var_Q\bigl(\|v\|_{QU}\bigr) = \frac{n/p+\mathcal K(U)} {n^2\kappa_p^2} -1,
  \qquad
  \mathcal K(U):= \sum_{i\ne j} \Phi\bigl(u_i^\top u_j\bigr).
\end{equation}
The rotational variance is thus independent of $v$ and depends on $U$ only
through $\mathcal K(U)$, so minimizing it is the minimum-energy problem
$\min_U\mathcal K(U)$.
\end{theorem}

\proofinsupp{\ref{sec:s-variance}}

\begin{proposition}[Variance floor]
\label{prop:floor}
For every $U\in\R^{p\times n}$ with unit columns,
\begin{equation}
\label{eq:floor}
  \mathcal{K}(U) \;=\; \sum_{i\ne j}\Phi\bigl(u_i^\top u_j\bigr)
  \;\ge\; n(n-1)\,\Phi(0) \;=\; \frac{2n(n-1)}{\pi p},
\end{equation}
with equality if and only if $u_i^\top u_j=0$ for every $i\ne j$, which is
attainable if and only if $n\le p$. Consequently, by \eqref{eq:var}, every
design and every unit $v$ satisfy
\begin{equation}
\label{eq:varfloor}
  \Var_Q\bigl(\|v\|_{QU}\bigr)
  \;\ge\; \frac{n/p + 2n(n-1)/(\pi p)}{n^2\kappa_p^2} \;-\; 1 .
\end{equation}
\end{proposition}

\proofinsupp{\ref{sec:s-floor}}

A designed set improves on i.i.d.\ directions only when $n>p$, the case in
which Section~\ref{sec:whichdesign} optimizes the design. For i.i.d.\ uniform directions the
variance is $\frac1n\bigl(1/(p\kappa_p^2)-1\bigr)$ (Supplement~\ref{sec:s-mc}), which
tends to $(\pi/2-1)/n$ as $p\to\infty$, and the floor \eqref{eq:varfloor} at
$n\le p$ has the same limit, so in high dimension a design adds nothing over
i.i.d.\ directions until $n$ exceeds $p$. When $n>p$ the floor is unattainable,
Supplement Algorithm~\salgdesign\ applies, and \eqref{eq:varfloor} bounds how far
from optimal its output can be.

\subsection{Calibration: the null distribution}
\label{sec:null}

The control limit should follow from the reference sample alone, with no
in-control windows simulated, so that calibration adds neither cost nor noise
to the chart. The null limit identifies the law of the statistic under $H_0$,
and its moments are computable from the reference.

Under $H_0$ the projected statistic converges to a weighted $\chi^2$ mixture,
because each direction contributes a Cram\'er--von Mises-type functional.
Since $\Ecal_1(\zeta_1,\zeta_2)=2\int(F_1-F_2)^2\,dz$ for univariate
$\zeta_1\sim F_1$ and $\zeta_2\sim F_2$
(Supplement~\ref{sec:s-cdf}), Proposition~\ref{prop:decomp} writes the projected
statistic as a weighted sum of $n$ such functionals, one per direction,
coupled through the common $X$; under $H_0$ the empirical CDF gaps converge
jointly to Brownian bridges, which gives the limit.

\begin{theorem}[Null limit]
\label{thm:null}
Let $F=G$ have a finite first moment, let $\widehat{\Ecal}_U$ be the
estimator \eqref{eq:energyhat} computed with $\|\cdot\|_U$ in place of
$\|\cdot\|$ from two samples of sizes $m_1$ and $m_2$, and let $m_1$ and
$m_2$ tend to infinity. Then
\[
  \frac{m_1m_2}{m_1+m_2}\,\widehat{\Ecal}_U
  \;\xrightarrow{d}\;
  \sum_{j\ge1}\lambda_j Z_j^2, \qquad Z_j \ \text{i.i.d. } N(0,1),
\]
where $\lambda_j=2\nu_j$ and the $\nu_j$ are the eigenvalues, under $F$, of the
distance-induced kernel
$k_U(x,y)=\tfrac12\bigl(\E\|x-X'\|_U+\E\|y-X'\|_U-\|x-y\|_U-\E\|X-X'\|_U\bigr)$
of the surrogate norm; the factor $2$ is the relation
$\Ecal_U = 2\,\mathrm{MMD}^2_{k_U}$ \citep[Theorem~22]{sejdinovic2013equivalence}.
\end{theorem}

\proofinsupp{\ref{sec:s-null}}

The statement holds for the rotated design conditionally on $Q$, which
licenses calibrating conditionally on the realized rotation. Given a
reference sample $x_1,\dots,x_M$, let $D_U$ be the matrix of
$\|x_k-x_\ell\|_U$ and $K=-\tfrac12 HD_UH$ with
$H=I-M^{-1}\mathbf1\mathbf1^\top$ the centering matrix, $\mathbf 1$ the
vector of ones; the eigenvalues of $2K/M$ estimate the
$\lambda_j$; forming $K$ costs $O(M^2n)$, the second moment needs only
$\|K\|_F$, and no windows are simulated.

\begin{proposition}[Moments of the limit]
\label{prop:nullmoments}
With $\lambda_j$ as in Theorem~\ref{thm:null},
\[
  \sum_{j}\lambda_j \;=\; \E\|X-X'\|_U
  \;=\; C\sum_{i=1}^{n}\E\bigl|u_i^\top(X-X')\bigr| ,
  \qquad
  \sum_j \lambda_j^2 \;=\; \lim_{M\to\infty}\frac{4\|K\|_F^2}{M^2},
\]
so the mean of the null limit needs no matrix: it is the same
$O(nm\log m)$ sorting computation as the statistic itself. The variance of the
limit is $2\sum_j\lambda_j^2$, with $\sum_j\lambda_j^2$ estimated by the
plug-in $4\|K\|_F^2/M^2$ or, with less of its $O(1/M)$ bias, by the
$U$-statistic form of Section~\ref{sec:calib}.
\end{proposition}

\proofinsupp{\ref{sec:s-nullmoments}}

The theory is not tied to the exponent $\alpha=1$ in $\|x-y\|^\alpha$, but
the $O(m\log m)$ algorithm is, so $\alpha=1$ is the only exponent at which
projection yields a computational advantage (Supplement~\suppalpha).

\section{Simulation study}
\label{sec:sim}

Three simulations test the results of Section~\ref{sec:theory} where their
premises hold exactly, and a fourth compares the chart with the nonparametric
alternatives. Each is summarized here with its main conclusion; the protocols,
settings, and secondary tables are in Supplement~\suppsim.

\subsection{Power and blindness}
\label{sec:simpower}

\begin{figure}[t]
\centering
\includegraphics[width=\textwidth]{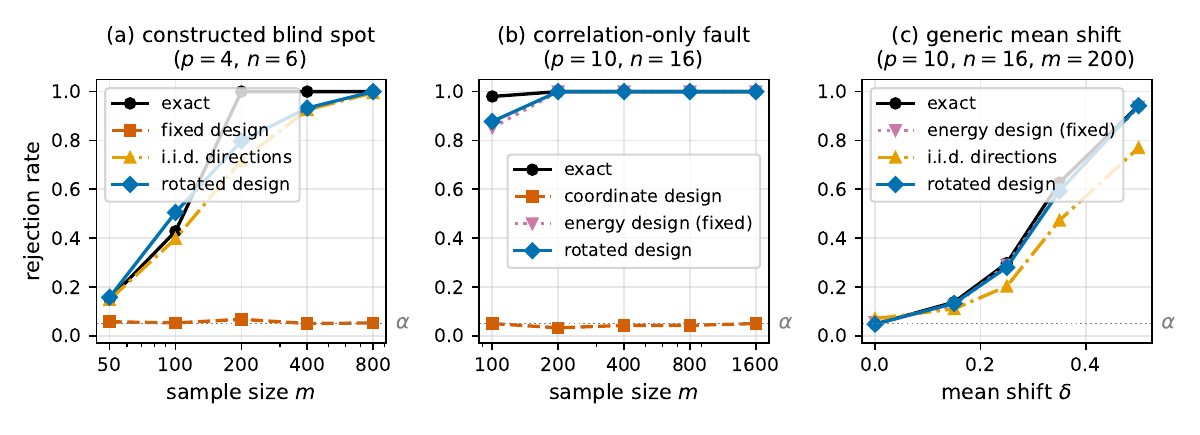}
\caption{Rejection rates of level-$0.05$ permutation tests, $400$ replications,
$199$ permutations each; the dotted line is the nominal level $0.05$. The
methods are the exact Euclidean energy statistic \eqref{eq:energyhat}
(exact); the projected statistic along the fixed set of directions whose
blind pair Theorem~\ref{thm:blind} constructs (fixed design) or along the $p$
coordinate directions, which is per-sensor monitoring (coordinate design);
the energy-minimizing design of Section~\ref{sec:whichdesign} used without
rotation (energy design, fixed); $n$ directions drawn uniformly at random
afresh for each replication (i.i.d.\ directions); and the proposed chart, the
energy-minimizing design under a Haar rotation (rotated design). In panel~(b)
the exact, energy-design and rotated-design curves coincide at $1$ from
$m=200$ onwards. The blind designs in (a) and (b) never rise above the
nominal level at any sample size: this is Theorem~\ref{thm:blind} in
practice.}
\label{fig:power}
\end{figure}

A fixed design is blind to the constructed alternative at every sample size,
and a rotated design is not. Figure~\ref{fig:power} reports rejection rates of
level-$0.05$ permutation tests over $400$ replications. Panel~(a) is the pair
of Theorem~\ref{thm:blind} at $p=4$, $n=6$: the fixed design rejects at
$0.05$--$0.07$, its nominal level, for every per-sample size $m$ from $50$ to
$800$, while the
exact statistic \eqref{eq:energyhat} reaches power $1$ by $m=200$ and the
rotated design by $m=800$.
Panel~(b) is a correlation-only change at $p=10$, $n=16$, with every marginal
unchanged: the coordinate design stays at the level, while the exact
statistic, a fixed energy-minimizing design, and the rotated design all reach
$1$ by $m=200$. Panel~(c) is a mean shift, where no design is blind and $n=16$
designed directions recover the full power of the exact statistic ($0.94$
against $0.94$ at shift size $\delta=0.5$) whereas i.i.d.\ directions reach
$0.77$.
Panels~(a) and~(b) are Theorem~\ref{thm:blind} in practice, the rotated curves
are Theorem~\ref{thm:unbiased}, and panel~(c) is the variance reduction of
Table~\ref{tab:varreduction} appearing as power.

\subsection{Streaming distribution-shift monitoring}
\label{sec:app}

\begin{figure}[t]
\centering
\includegraphics[width=\textwidth]{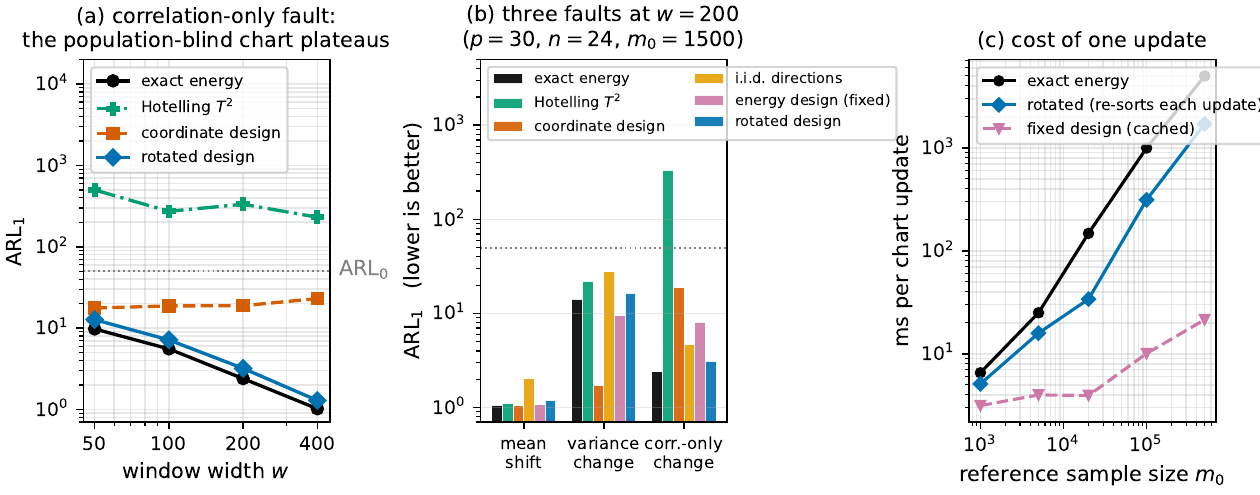}
\caption{Streaming distribution-shift monitoring, $p=30$ sensors, design size
$n=24$, reference $m_0=1500$, nominal $\ARL_0=50$. The charts are the exact
Euclidean energy chart \eqref{eq:energyhat} (exact energy); Hotelling's
$T^2$; and the projected energy chart along the $p$ coordinate directions,
which is per-sensor monitoring (coordinate design), along $n$ directions
drawn uniformly at random once and then kept (i.i.d.\ directions), along the
energy-minimizing design of Section~\ref{sec:whichdesign} without rotation
(energy design, fixed), and along that design under a Haar rotation, the
proposed chart (rotated design). (a) Correlation-only fault: $\ARL_1$ against
window width. Charts with a first-order signal drive $\ARL_1$ toward $1$; the
population-blind coordinate design plateaus near $18$--$23$, and Hotelling's
$T^2$ never detects. (b) Three fault types at $w=200$. The coordinate design
wins on the coordinate-aligned variance fault and loses substantially on the
correlation-only fault: designs are not universally ordered. (c) Wall-clock
cost of one chart update against reference size, for the exact chart, the
rotated design with a fresh rotation and a re-sort of the reference at every
update, and a fixed design whose sorted reference projections are cached
once.}
\label{fig:monitoring}
\end{figure}

In streaming use the rotated chart tracks the exact chart, a population-blind
chart alarms only through dispersion, and the cost advantage appears at the
reference sizes that motivate the method. The setting is $p=30$ correlated
sensors, $n=24$ directions, a reference of $m_0=1500$, a sliding window of
width $w$, and a nominal $\ARL_0=50$, with three fault types: a mean shift in
a subset of sensors, a variance inflation in the same subset, and a change in
the cross-correlation matrix that leaves every marginal unchanged.
Figure~\ref{fig:monitoring} reports the results.

A blind chart is not silent, but its alarms do not sharpen with more data.
On the correlation-only fault the population statistic of the coordinate
design is zero by Proposition~\ref{prop:decomp}, yet the chart alarms at about
three times its false-alarm rate, because the fault inflates
the sampling variance of its statistic ($0.0142\to0.0183$ at $w=100$) without
moving its mean. Panel~(a) shows the consequence: as the window widens from
$50$ to $400$ the exact and rotated charts drive $\ARL_1$ toward $1$
($9.8\to1.0$ and $12.7\to1.3$), the coordinate design plateaus at $18$--$23$,
and Hotelling's $T^2$ never detects. A permutation test on the same fault sits
at its nominal level (Figure~\ref{fig:power}(b)), because it recalibrates
conditionally on the pooled sample and a dispersion change cancels; a fixed
Phase-I limit does not cancel it.

Designs are not universally ordered, which is itself an argument for
randomization. At $w=200$ (panel~(b)) the rotated design tracks the exact chart
on the correlation fault ($\ARL_1$ of $3.1$ against $2.4$), every energy chart
alarms almost immediately on the mean shift, and on the coordinate-aligned
variance fault the coordinate design is the best chart ($1.7$, against $14.2$
for the exact chart), because a design aligned with the fault concentrates
its sensitivity where the signal is. A rotated design has neither a
systematic blind spot nor a systematic alignment; what it pays is rotation
noise, so on faults that a fixed design can already see it alarms somewhat
later.

The cost advantage is realized at large reference sizes. With the reference
projections cached, one update costs $21.4$\,ms at $m_0=5\times10^5$ against
$5.0$\,s for the exact chart (panel~(c)), a factor of $232$; the factor is $99$
at $m_0=10^5$ and $2$ at $m_0=10^3$. A rotated design that re-sorts at every
update costs $1.7$\,s and recovers only a factor of $2.9$, which is why the
rotation cache of Section~\ref{sec:cache} matters.

\subsection{Calibration from the null distribution}
\label{sec:nullcalib}

The closed-form limit of Theorem~\ref{thm:null} calibrates the chart with no
detectable calibration variance, at a stable bias. In the setting of
Section~\ref{sec:app} with $m_0=4000$ and $w=100$, over $24$ independent
Phase-I draws, fitting a Gamma distribution to the two moments of
Proposition~\ref{prop:nullmoments} gives a realized $\ARL_0$ whose relative
interquartile range, $0.15$, equals the floor set by measuring $\ARL_0$ from
$4000$ evaluation windows, whereas simulating $500$ or $2000$ in-control
windows gives $0.43$ and $0.32$ at $2.5$ to $10$ times the cost. The theory
route realizes a median $\ARL_0$ of $43$ against the target of $50$, a $14\%$
shortfall that is a stable multiplicative factor rather than noise, so a
practitioner who needs $\ARL_0=50$ targets a nominal $58$. The comparison of
the Gamma and spectral approximations, the $U$-statistic correction to the
second moment, and two caveats are in Supplement~\suppsim.

\begin{table}[t]
\centering
\caption{All charts at $p=30$, $n=24$, $m_0=1500$, $w=200$, calibrated to a
common $\ARL_0=50$ (nominal alarm rate $0.02$) on the same in-control draws.
Power from $1000$ faulted windows per cell; cost is the mean over the $2000$
calibration updates. Best power in each column in bold; the proposed chart in
italics. No chart wins on all three faults: the omnibus statistics win on the
correlation fault and the anti-rank statistic on the variance fault, while the
proposed chart keeps $75$--$90\%$ of the exact energy chart's power at $40\%$
of its cost per update.}
\label{tab:competitors}
\begin{tabular}{lrrrr}
\toprule
 & & \multicolumn{3}{c}{power} \\
\cmidrule(lr){3-5}
chart & ms/update & correlation & mean & variance \\
\midrule
\multicolumn{5}{l}{\emph{energy charts and the parametric baseline}}\\
exact energy                 & $7.6$  & $0.399$ & $0.945$ & $0.161$ \\
\emph{rotated design}        & $3.1$  & $0.299$ & $0.852$ & $0.121$ \\
i.i.d.\ directions           & $2.5$  & $0.219$ & $0.499$ & $0.056$ \\
coordinate design            & $2.8$  & $0.052$ & $\mathbf{0.963}$ & $0.953$ \\
Hotelling $T^2$              & $0.3$ & $0.004$ & $0.893$ & $0.062$ \\
\midrule
\multicolumn{5}{l}{\emph{nonparametric multivariate SPC}}\\
spatial-sign EWMA \citep{zou2011multivariate} & $1.8$ & $0.157$ & $0.123$ & $0.038$ \\
anti-rank \citep{qiu2001rank}                 & $0.4$ & $0.059$ & $0.031$ & $\mathbf{0.994}$ \\
\midrule
\multicolumn{5}{l}{\emph{omnibus change detection}}\\
kernel MMD \citep{gretton2012kernel}          & $11.9$ & $0.956$ & $0.934$ & $0.452$ \\
graph edge count \citep{chu2019asymptotic}    & $19.9$ & $\mathbf{1.000}$ & $0.157$ & $0.791$ \\
\bottomrule
\end{tabular}
\end{table}

\subsection{Comparison with nonparametric alternatives}
\label{sec:competitors}

No chart wins on all three fault types, and among the charts that are
consistent against every alternative the proposed one is the only one that
uses the full reference at plant scale with a limit that need not be
simulated. Table~\ref{tab:competitors} compares, at the settings of
Section~\ref{sec:app} and a common $\ARL_0=50$, the energy charts and
Hotelling's $T^2$ with the spatial-sign EWMA of \citet{zou2011multivariate},
the anti-rank statistic of \citet{qiu2001rank}, a Gaussian-kernel MMD
\citep{gretton2012kernel}, and a graph edge count \citep{chu2019asymptotic},
each at its best configuration (Supplement~\suppsim).

The sign and rank charts have no first-order signal against the dependence
and scale faults, as Proposition~\ref{prop:signblind} predicts. Their
population statistics under the correlation-only and variance faults equal
their in-control values to the third decimal (Supplement
Table~\stabsignal), and their power against the correlation fault is $0.157$
and $0.059$ at a nominal $0.02$; what the sign chart achieves is the
dispersion effect of Section~\ref{sec:app}, not detection. The anti-rank
statistic, which the proposition does not cover, is nevertheless the best
chart in the study on the variance fault ($0.994$), because inflating the
scale of a few sensors makes them extreme within an observation.

On the simulated correlation fault the two omnibus charts detect better than
every energy chart, and the gap is the kernel rather than the projection. The
kernel MMD reaches $0.956$ and the edge count $1.000$ against $0.399$ for the
exact energy chart and $0.299$ for the rotated design; the exact chart is
beaten by the same margin as the projected one, so no choice of directions
would close it. A Gaussian kernel at the median bandwidth is better matched to
a Gaussian correlation shift in $p=30$ than the distance kernel is. The gap
does not survive either benchmark: the two statistics are indistinguishable
on Tennessee Eastman (Section~\ref{sec:tepresults}), and on MetroPT-3 the
ordering depends on the calibration schedule (Section~\ref{sec:metrocomp}).

Cost decides which charts can use the reference at all. At $m_0=10^6$ a
full-reference MMD costs $5827$\,ms per update against $11$\,ms for the
projected chart, with an $O(m_0^2p)$ setup that could not be computed at that
size (Supplement Table~\stabcost). A subsampled MMD on $2000$ points matches
the projected chart's cost and keeps its power on this fault (Supplement
Table~\stabbudget), but it discards $99.8\%$ of the reference, its limit must
be simulated, and its bandwidth is fixed before the fault is seen, with
correlation-fault power running from $1.000$ to $0.178$ across a sixteen-fold
bandwidth range. The projected chart uses all $10^6$ rows through a sort and
has a limit in closed form (Theorem~\ref{thm:null}).

\section{Case study I: the Tennessee Eastman process}
\label{sec:tep}

The Tennessee Eastman process is the standard benchmark for multivariate
process monitoring: a simulated chemical plant with $p=52$ variables and
twenty programmed faults \citep{downs1974tennessee,rieth2017additional},
three of which have long been known to be hard to detect. The screening
diagnostic identifies those three in advance, and the proposed chart
reproduces the exact $52$-dimensional energy chart on all twenty faults at a
fraction of its cost. Protocol, per-fault results and the nonparametric
comparison are in Supplement~\supptep.

\subsection{Screening identifies the hard faults}
\label{sec:tepdiag}

The screening diagnostic singles out faults $3$, $9$ and $15$, the three the
literature calls hard, before any chart is run. The reference is $300$
fault-free runs, $200$ more calibrate the limits, every window is a block
within one run, and every variable is standardized. For each fault the screening statistic \eqref{eq:screen} is divided by its
value between two disjoint in-control samples, so that a ratio near one means
no sensor's own distribution has changed beyond sampling variation. Faults
$3$, $9$ and $15$ score $2.6$, $1.0$ and $1.5$; the other seventeen score
$27$ to $31{,}529$ (Supplement Table~\stabtepmarginal). The diagnostic also
says why these three are hard: their signal lies in the dependence among
sensors, the blind spot of Theorem~\ref{thm:blind} in industrial data.

\subsection{Chart performance and cost}
\label{sec:tepresults}

The designed directions reproduce the exact chart to within $1.5\%$, and
per-sensor monitoring fails exactly on the three hard faults. With $n=64$
directions, $w=100$, a $10^4$-row subsample of the reference and every chart
calibrated to $\ARL_0=50$, Table~\ref{tab:tepfidelity} measures how closely
each chart's detection profile over the twenty faults matches the exact
chart's, on a log scale on which $0$ is identical; i.i.d.\ directions are
$6.5$ times further off than the designed ones, as
Theorem~\ref{thm:variance} predicts.
Per-sensor monitoring, the coordinate design, is the worst energy chart and
fails exactly on faults $3$, $9$ and $15$ (Supplement Figure~\sfigtep). Other
charts win elsewhere: Hotelling's $T^2$ on three faults that act through a
small mean shift, and every energy chart on fault~$14$, where the
spatial-sign chart never alarms, which is Proposition~\ref{prop:signblind}
on a real plant; the kernel MMD and the exact energy chart are
indistinguishable on the hard faults. The window-width diagnostic of
Section~\ref{sec:app} is inconclusive here, because the series is serially
dependent and a window of $400$ observations carries roughly $70$ effective
ones. On the complete $150{,}000$-row reference one update costs $529$\,ms
for the exact chart and $9.7$\,ms with the rotation cache; re-sorting at
every update would cost $695$\,ms, slower than the exact chart.

\begin{table}[t]
\centering
\caption{Fidelity to the exact Euclidean energy chart on the Tennessee Eastman
benchmark: the mean over all twenty faults of $|\log r|$, where $r$ is a
chart's $\ARL_1/\ARL_0$ divided by the exact chart's, at a matched budget of
$n=64$ directions. Smaller is a closer reproduction of the
exact chart; the proposed chart in italics. Designed directions reproduce the
exact chart to within $1.5\%$ and the proposed chart to within $5.5\%$, closer
than i.i.d.\ directions and far closer than per-sensor monitoring.
Hotelling's $T^2$ is a different statistic and is listed for scale.}
\label{tab:tepfidelity}
\begin{tabular}{lrl}
\toprule
chart & deviation & note \\
\midrule
energy design (fixed)      & $0.0153$ & designed directions, \S\ref{sec:whichdesign} \\
\emph{rotated design}      & $0.0546$ & one Haar rotation per update \\
i.i.d.\ directions         & $0.0998$ & the Monte Carlo baseline \\
coordinate design          & $0.1287$ & per-sensor monitoring \\
\midrule
Hotelling $T^2$            & $0.5828$ & (different statistic) \\
\bottomrule
\end{tabular}
\end{table}

\section{Case study II: MetroPT-3}
\label{sec:metro}

MetroPT-3 is the opposite case: $p=15$ sensors on the air production unit of
a metro train compressor over six months, $1.5$ million observations and four
reported air leaks \citep{veloso2022metropt}. The leaks are visible in the
individual sensors, per-sensor monitoring accordingly works, and we would not
recommend the proposed chart for this plant; what the case establishes is
scale, since at a reference of one million rows (Section~\ref{sec:metrocost})
the exact energy chart is unusable and the proposed chart runs in about fifteen milliseconds per update
(Supplement~\suppmetro).

\subsection{Screening and detection}
\label{sec:metrodetect}

Every leak is visible in the sensor marginals, the opposite verdict from
Tennessee Eastman, and Hotelling's $T^2$ detects at least as early as any
energy chart. Phase~I is the first two months; windows of $w=100$ are two
minutes apart, and because the series is serially dependent at that spacing
the limits are calibrated empirically (Section~\ref{sec:calib}). Every leak
scores $28$ to $40$ times the in-control level of \eqref{eq:screen}.
Detection agrees: two leaks are caught immediately by
every chart, on a third the designed energy charts trail Hotelling's $T^2$ by
five to seven updates (i.i.d.\ directions by $22$), and the fourth is caught by $T^2$ alone (Supplement
Table~\stabmetro). An air leak lowers pressures, a mean shift in a few
sensors, which is exactly what $T^2$ is built for.

\subsection{Calibration matters more than the statistic}
\label{sec:metrocomp}

With the nonparametric charts added, the ranking of six charts reverses on
the calibration rule alone (Supplement Table~\stabmetrocomp). With a limit
from an adjacent fault-free stretch the energy charts catch three leaks and
the kernel MMD misses three; with a limit matched to a $1\%$ alarm rate over
six months of nominally fault-free data the energy charts catch nothing and
the spatial-sign chart catches three. The reason is unreported change in the
``fault-free'' data, which omnibus charts react to and the sign chart, by
Proposition~\ref{prop:signblind}, cannot see. Partially labeled data cannot
rank these statistics.

\subsection{Cost at a large reference size}
\label{sec:metrocost}

The speed-up over the exact chart reaches $151$ at a reference of
$m_0=10^6$ rows (Table~\ref{tab:metrocost}), where the exact chart also needs its one-off reference term, about six hours
of computation, against $nR$ sorts of the reference for the proposed chart. A fresh rotation at every update is slower than the exact
chart at every size, which is why rotations are cached. A full-reference
kernel MMD is as unusable as the exact chart, and the subsampled kernel and
graph charts match the projected chart's cost only by discarding $99.8\%$ or
more of the reference (Supplement~\suppmetro).

\begin{table}[t]
\centering
\small
\caption{MetroPT-3. Wall-clock cost of one chart update, $w=100$, $p=15$,
$n=32$, against reference size. ``Fixed'' caches the sorted reference
projections once; ``rotation cache'' pre-sorts $R=8$ rotations and picks one per
update; ``fresh rotation'' draws a new $Q$ at every update and must re-sort.}
\label{tab:metrocost}
\begin{tabular}{rrrrrr}
\toprule
$m_0$ & exact & fixed & rotation cache & exact/cache & fresh rotation \\
\midrule
$10^4$      & $21.7$\,ms   & $3.0$\,ms  & $3.4$\,ms  & $6.3\times$   & $28.2$\,ms \\
$10^5$      & $189$\,ms    & $5.0$\,ms  & $3.5$\,ms  & $53.8\times$  & $211$\,ms \\
$5\times10^5$ & $1146$\,ms & $7.4$\,ms  & $10.8$\,ms & $106.0\times$ & $1632$\,ms \\
$10^6$      & $2216$\,ms   & $10.1$\,ms & $14.7$\,ms & $150.8\times$ & $2955$\,ms \\
\bottomrule
\end{tabular}
\end{table}

\section{Discussion}
\label{sec:disc}

This paper introduced a control chart that estimates the energy distance
along a small set of projection directions whose common orientation is
randomized, and against the current alternatives it is competitive on every
count that matters at plant scale. It is consistent against every change in
the joint distribution, which the per-sensor, sign and rank charts are not;
it reproduces the exact energy chart on Tennessee Eastman; its cost per
update grows only logarithmically in the reference size, so on a million-observation reference
it is $151$ times faster than the exact chart; and among the consistent
charts it is the only one whose control limit follows from the reference in
closed form, with no in-control windows simulated. No chart wins everywhere,
and Hotelling's $T^2$ remains the better choice for a fault that acts through
a mean shift. The projected statistic \eqref{eq:chartstat} is exact rather
than approximate, so the question to ask of a projection design is which
alternatives survive the projection, not how well its norm approximates the
Euclidean one; for any fixed design some always do, and the random rotation
is what removes them. Supplement~\supplimits\ sets out four limitations:
dispersion alarms of blind designs, the variance cost of randomization,
serial dependence, and detection without diagnosis.

Two extensions are natural: the surrogate norm raised to a power
$\alpha\in(0,1)$ has strong negative type \citep{lyons2013distance} and would
remove the blind spots of fixed designs, at the price of both the split across
directions and the $O(m\log m)$ algorithm (Supplement~\suppalpha); and a Phase-I analysis on the same statistic would
scan candidate change points without the quadratic cost of energy-based
change-point detection \citep{matteson2014nonparametric}.

\section*{Funding}
\stmtFunding

\section*{Disclosure statement}
\stmtDisclosure

\section*{Declaration of generative AI use}
\stmtAI

\section*{Author contributions}
\stmtCredit

\section*{Data availability statement}
Both case studies use publicly archived data: the Tennessee Eastman
simulation archive (Harvard Dataverse, \texttt{doi:10.7910/DVN/6C3JR1}) and
MetroPT-3 (UCI Machine Learning Repository, dataset 791,
\texttt{doi:10.24432/C5VW3R}). Every theoretical claim is verified
numerically and every figure and table is regenerated by code in
the public repository that accompanies the paper.

\bigskip
\begin{center}
{\large\bf SUPPLEMENTARY MATERIAL}
\end{center}

\begin{description}
\item[Supplement:] Sections S1--S9: notation, proofs of every result in the
  main text, the numerical verification of each theoretical claim, the full
  simulation, Tennessee Eastman and MetroPT-3 protocols with additional
  results, other exponents of the surrogate norm, and limitations. Appended to this document,
  after the references.
\item[Code:] Python code (\texttt{numpy}, \texttt{scipy},
  \texttt{matplotlib}) that regenerates every figure and table and runs the
  numerical checks, with scripts that fetch both public data sets.
  (repository; see the data
  availability statement)
\end{description}

\bibliography{refs}

\clearpage
\setcounter{section}{0}\setcounter{subsection}{0}
\setcounter{table}{0}\setcounter{figure}{0}
\setcounter{equation}{0}\setcounter{algorithm}{0}
\renewcommand{\thesection}{S\arabic{section}}
\renewcommand{\thetable}{S\arabic{table}}
\renewcommand{\thefigure}{S\arabic{figure}}
\renewcommand{\theequation}{S.\arabic{equation}}
\renewcommand{\thealgorithm}{S\arabic{algorithm}}
\def\theHsection{S\arabic{section}}
\def\theHtable{S\arabic{table}}
\def\theHfigure{S\arabic{figure}}
\def\theHequation{S.\arabic{equation}}
\def\theHalgorithm{S\arabic{algorithm}}

\begin{center}
{\LARGE\bf Supplementary Material}
\end{center}
\pdfbookmark[0]{Supplementary Material}{supplementary-material}
\medskip

\noindent
References cited in this supplement are listed in the References of the
main text above.

\noindent
This supplement collects the proofs of every result stated in the main text,
together with a numerical verification of each that admits one. Results are restated
under their main-text numbers, so the supplement can be read on its own.
Section~\ref{sec:s-notation} fixes the notation and repeats the definitions the
proofs use; Sections~\ref{sec:s-sec2} and~\ref{sec:s-sec3} give the proofs for
main-text \msectheory; Section~\ref{sec:s-verify} reports the numerical
checks. Sections~\ref{sec:s-sim} to~\ref{sec:s-metro} carry the protocols and
additional results of the simulation study and the two case studies,
Section~\ref{sec:s-alpha} treats other exponents, and
Section~\ref{sec:s-limits} lists the limitations of the chart.

\section{Notation recalled}
\label{sec:s-notation}

$\sph$ is the unit sphere in $\R^p$ with normalized surface measure $\sigma$;
$\|\cdot\|$ is the Euclidean norm; $U=[u_1\ \cdots\ u_n]\in\R^{p\times n}$
always has unit columns; $[n]=\{1,\dots,n\}$. Throughout, $\theta$ denotes a
generic point of $\sph$, $m$ a sample size and $w$ a window width. We write
\[
  \kappa_p \;=\; \E_{v\sim\sigma}|u^\top v|
  \;=\; \frac{\Gamma(p/2)}{\sqrt\pi\,\Gamma(\tfrac{p+1}{2})} ,
\]
so $\kappa_1=1$, $\kappa_2=2/\pi$ and $\kappa_p\sim\sqrt{2/(\pi p)}$, and
Cauchy's formula reads $\int_{\sph}|u^\top v|\,d\sigma(u)=\kappa_p\|v\|$
exactly.

For independent samples in $\R^p$ from $F$ and $G$, the two-sample energy
statistic \citep{szekely2004testing} is
\begin{equation}
\label{eq:s-energy}
  \Ecal(F,G) \;=\; 2\,\E\|X-Y\| - \E\|X-X'\| - \E\|Y-Y'\| ,
\end{equation}
in which $X,X'$ are independent draws from $F$ and $Y,Y'$ independent draws
from $G$. The projected surrogate norm is
\begin{equation}
\label{eq:s-surrogate}
  \|v\|_U \;=\; C\sum_{i=1}^{n}\bigl|u_i^\top v\bigr| ,
  \qquad C>0 ,
\end{equation}
and $\Ecal_U$ denotes \eqref{eq:s-energy} computed with $\|\cdot\|_U$ in place
of $\|\cdot\|$. For a Haar-distributed $Q\sim\mathrm{Haar}(\Orth(p))$ the randomly
rotated surrogate takes $C=1/(n\kappa_p)$ and directions $Qu_1,\dots,Qu_n$,
written $\|\cdot\|_{QU}$. Finally $\Ecal_1$ is the univariate energy distance,
$\Phi(r)=\E_{\theta\sim\sigma}\bigl[|a^\top\theta|\,|b^\top\theta|\bigr]$ with
$r=a^\top b$, and $\mathcal{K}(U)=\sum_{i\ne j}\Phi(u_i^\top u_j)$.

\section{Proofs for \msecdecomp: detectability}
\label{sec:s-sec2}

\subsection{\mtdecomp\ (exact decomposition)}
\label{sec:s-decomp}

\begin{proposition*}[\mtdecomp\ restated]
Let $\|v\|_U=C\sum_i|u_i^\top v|$ and let $\Ecal_U$ denote the energy distance
\eqref{eq:s-energy} computed with $\|\cdot\|_U$ in place of $\|\cdot\|$. Then
for all $F,G$ with finite first moments,
\begin{equation}
\label{eq:s-decomp}
  \Ecal_U(F,G) \;=\; C\sum_{i=1}^n \Ecal_1\bigl(u_i^\top X,\ u_i^\top Y\bigr),
\end{equation}
where $\Ecal_1$ is the univariate energy distance. In particular
$\Ecal_U(F,G)\ge0$, and $\Ecal_U(F,G)=0$ if and only if $u_i^\top X$ and
$u_i^\top Y$ are equal in distribution for every $i=1,\dots,n$.

The same holds for distance covariance $\dcov^2$: if $\|\cdot\|_{U}$ and
$\|\cdot\|_{U'}$ are surrogates on the $X$- and $Y$-spaces, built from $n_U$
directions $u_i$ with constant $C_U$ and $n_{U'}$ directions $u'_j$ with
constant $C_{U'}$, then
\begin{equation}
\label{eq:s-dcovdecomp}
  \dcov^2_{U,U'}(X,Y) \;=\; C_U C_{U'} \sum_{i=1}^{n_U}\sum_{j=1}^{n_{U'}}
    \dcov^2\bigl(u_i^\top X,\ {u'_j}^\top Y\bigr).
\end{equation}
\end{proposition*}

\begin{proof}
Immediate from linearity: $\|x-y\|_U=C\sum_i|u_i^\top x-u_i^\top y|$, so each of
the three expectations in \eqref{eq:s-energy} splits across $i$, and the $i$-th
group of three terms is $\Ecal_1(u_i^\top X,u_i^\top Y)$. Nonnegativity and the
equality condition follow from the corresponding univariate facts. For
\eqref{eq:s-dcovdecomp}, the double-centered distance matrices satisfy
$\widetilde A = C_U\sum_i \widetilde A^{(i)}$ with
$A^{(i)}_{k\ell}=|u_i^\top(X_k-X_\ell)|$, and $\dcov^2$ is bilinear in
$(\widetilde A,\widetilde B)$.
\end{proof}

\subsection{\mtblind\ (blind spots)}
\label{sec:s-blind}

\begin{theorem*}[\mtblind\ restated]
Let $p\ge2$, $n\ge1$, and let $u_1,\dots,u_n\in\sph$ be arbitrary.
For each $i\in[n]$, choose $z_i\in\R^p\setminus\{ \mathbf{0}\}$ such that
$u_i^\top z_i=0$, and set
\[
  F = \Unif\Bigl\{\textstyle\sum_{i\in S} z_i \;:\; S\subseteq[n],\ |S| \text{ even}\Bigr\},
  \qquad
  G = \Unif\Bigl\{\textstyle\sum_{i\in S} z_i \;:\; S\subseteq[n],\ |S| \text{ odd}\Bigr\},
\]
each a uniform distribution on $2^{n-1}$ atoms counted with multiplicity.
If $X\sim F$ and $Y\sim G$, then
\[
  u_i^\top X \overset{d}{=} u_i^\top Y
  \qquad\text{for every }i\in[n].
\]
Hence $\Ecal_U(F,G)=0$ for every scaling $C$, whereas
$F\neq G$ and $\Ecal(F,G)>0$.
\end{theorem*}

\begin{proof}
With $\phi_F,\phi_G$ the characteristic functions,
\[
  \phi_F(\xi)-\phi_G(\xi)
  = 2^{-(n-1)}\!\!\sum_{S\subseteq[n]}\!(-1)^{|S|} e^{\mathrm{i}\langle\xi,\sum_{i\in S}z_i\rangle}
  = 2^{-(n-1)}\prod_{i=1}^n\Bigl(1-e^{\mathrm{i}\langle\xi,z_i\rangle}\Bigr).
\]
At $\xi=t u_j$ the $j$-th factor is $1-e^{\mathrm{i}t\,u_j^\top z_j}=0$, so
$\phi_F=\phi_G$ on the line $\R u_j$ for each $j$; that is, the projections onto
$u_j$ have identical characteristic functions and hence identical laws. Apply
\mtdecomp.

For $F\neq G$: the displayed product vanishes identically only if some factor
does, i.e.\ only if some $z_i=0$, which is excluded. Hence
$\phi_F\not\equiv\phi_G$ and $F\ne G$. Since the energy distance under the
Euclidean norm characterizes equality of distributions
\citep{szekely2004testing}, $\Ecal(F,G)>0$.
\end{proof}

\subsection{\mtsignblind\ (sign and rank charts are blind to symmetric faults)}
\label{sec:s-signblind}

\begin{proposition*}[\mtsignblind\ restated]
Write $S(v)=v/\|v\|$ for $v\ne0$ and $S(0)=0$. Let $\mu\in\R^p$ and let
$A\in\R^{p\times p}$ be fixed. If $X-\mu$ is centrally symmetric, meaning
$X-\mu\overset{d}{=}-(X-\mu)$, then $\E\,S(A(X-\mu))=0$. If moreover $X$ and
$X'$ are independent and $X-\mu$, $X'-\mu$ are both centrally symmetric, then
$\E\,S(X-X')=0$.
\end{proposition*}

\begin{proof}
Put $Z=A(X-\mu)$. Since $X-\mu\overset{d}{=}-(X-\mu)$ and $A$ is fixed and
linear, $Z\overset{d}{=}-Z$. The map $S$ is odd, $S(-z)=-S(z)$ for all $z$
including $z=0$, so $S(Z)\overset{d}{=}S(-Z)=-S(Z)$. As $\|S(\cdot)\|\le1$ the
expectation exists, and a random vector equal in distribution to its own
negative has $\E\,S(Z)=-\E\,S(Z)$, hence $\E\,S(Z)=0$.

For the second claim put $W=X-\mu$ and $W'=X'-\mu$, independent with
$W\overset{d}{=}-W$ and $W'\overset{d}{=}-W'$. Then $X-X'=W-W'$ and, by
independence, $W-W'\overset{d}{=}(-W)-(-W')=-(W-W')$. Apply the first argument
with $A=I$ and $\mu=0$.
\end{proof}

\begin{remark*}
Neither conclusion uses ellipticity, a density, or finite moments of $X$; only
central symmetry about a common center, and that the standardization $A$ does
not depend on the sample being charted. In particular the result is unaffected
by which scatter functional supplies $A$, so estimating it by Tyler's
M-estimator \citep{tyler1987distribution}, as \citet{zou2011multivariate} do,
does not change it. Zero population signal does not imply zero alarms: a fault
may still change the sampling dispersion of the charting statistic, which is a
distinct and much weaker mode of detection, discussed in \msecapp\ of the main
text.
\end{remark*}

\subsection{\mtunbiased\ (unbiasedness and consistency)}
\label{sec:s-unbiased}

\begin{theorem*}[\mtunbiased\ restated]
For every $v\in\R^p$, $\E_Q\|v\|_{QU}=\|v\|$. Consequently, for all $F,G$ with
finite first moments,
\[
  \E_Q\,\Ecal_{QU}(F,G) \;=\; \Ecal(F,G).
\]
Moreover, if $F\ne G$ then $\Prob_Q\bigl(\Ecal_{QU}(F,G)>0\bigr)>0$, and the
$n_{\mathrm{rot}}$-fold average converges almost surely to $\Ecal(F,G)>0$ as
$n_{\mathrm{rot}}\to\infty$. Hence the rotated procedure is consistent against
every fixed alternative, in contrast with \mtblind.
\end{theorem*}

\begin{proof}
For fixed $v\ne0$, $Q^\top v/\|v\|\sim\Unif(\sph)$, so
$\E_Q|(Qu_i)^\top v| = \|v\|\,\E_{\theta\sim\sigma}|u_i^\top\theta| = \kappa_p\|v\|$;
summing over $i$ and multiplying by $1/(n\kappa_p)$ gives the first claim, and
Fubini gives the second.

For consistency, put $g(\theta)=\Ecal_1(\theta^\top X, \theta^\top Y)$ for
$\theta\in\sph$. Then $g\ge0$ and $g$ is continuous, and by Cauchy's formula
$\int_{\sph}g\,d\sigma=\kappa_p\,\Ecal(F,G)>0$, so the open set $\{g>0\}$ has
positive measure. By \mtdecomp,
$\Ecal_{QU}(F,G)=\tfrac{1}{n\kappa_p}\sum_i g(Qu_i)$, which is strictly positive
whenever $Qu_1\in\{g>0\}$, an event of probability $\sigma(\{g>0\})>0$. The
final claim is the strong law applied to i.i.d.\ copies of
$\Ecal_{QU}(F,G)\in[0,\infty)$ with mean $\Ecal(F,G)$.
\end{proof}

\subsection{\mtcache\ (rotation cache)}
\label{sec:s-cache}

\begin{proposition*}[\mtcache\ restated]
Let $F\ne G$ have finite first moments, let
$g(\theta)=\Ecal_1(\theta^\top X, \theta^\top Y)$ and $\beta=\sigma(\{g>0\})$,
which is strictly positive by the argument in \mtunbiased. Fix a design $U$ and
draw $R$ independent Haar rotations $Q_1,\dots,Q_R$, using one chosen uniformly
at random at each use. Then
\[
  \Prob\bigl(\Ecal_{Q_rU}(F,G)=0 \ \text{for all } r=1,\dots,R\bigr)
  \;\le\; (1-\beta)^R .
\]
The per-use cost is exactly that of a fixed design; only the one-off setup and
the memory are multiplied by $R$.
\end{proposition*}

\begin{proof}
$\Ecal_{Q_rU}(F,G)=0$ forces $g(Q_ru_i)=0$ for every $i$, in particular for
$i=1$, and $\Prob(Q_ru_1\in\{g>0\})=\beta$ because $Q_ru_1$ is uniform on
$\sph$. The rotations are independent.
\end{proof}

\section{Proofs for \msecvariance\ and \msecnull: efficiency and calibration}
\label{sec:s-sec3}

\subsection{\mtvariance\ (variance identity)}
\label{sec:s-variance}

\begin{theorem*}[\mtvariance\ restated]
Let $a,b\in\sph$ with $r=a^\top b$, and define
\[
  \Phi(r) = \E_{\theta\sim\sigma}\bigl[|a^\top\theta|\,|b^\top\theta|\bigr].
\]
Then
\begin{equation}
\label{eq:s-phi}
  \Phi(r) = \frac{2}{\pi p} \Bigl(\sqrt{1-r^2}+r\arcsin r\Bigr),
  \qquad
  \Phi'(r) = \frac{2}{\pi p}\arcsin r.
\end{equation}
Moreover, $\Phi$ is even and positive definite on $\sph$, with
$\Phi(1)=1/p$. For every unit vector $v$,
\begin{equation}
\label{eq:s-var}
  \Var_Q\bigl(\|v\|_{QU}\bigr) = \frac{n/p+\mathcal K(U)} {n^2\kappa_p^2} -1,
  \qquad
  \mathcal K(U):= \sum_{i\ne j} \Phi\bigl(u_i^\top u_j\bigr).
\end{equation}
In particular, the rotational variance is independent of $v$. For fixed $n$ and $p$, its dependence on the base design $U$ is entirely through $\mathcal K(U)$. Consequently, minimizing the rotational variance over admissible choices of $U$ is equivalent to the minimum-energy problem $\min_U \mathcal K(U)$.
\end{theorem*}

\begin{proof}
Let $\xi\sim N(0,I_p)$, so $\theta=\xi/\|\xi\|\sim\sigma$ independently of
$\|\xi\|$; hence $\E|a^\top\xi||b^\top\xi|=\E\|\xi\|^2\cdot\Phi(r)=p\,\Phi(r)$.
For a standard bivariate normal pair $(Z_1,Z_2)$ with correlation $r$,
$\E|Z_1Z_2|=\tfrac2\pi(\sqrt{1-r^2}+r\arcsin r)$, which gives \eqref{eq:s-phi}; the
derivative follows since the two $r/\sqrt{1-r^2}$ terms cancel. Evenness holds
because $r\arcsin r$ is even, as it must since $\Phi$ is invariant under
$b\mapsto-b$. Positive definiteness is immediate: $\Phi$ is the Gram kernel of
the family $\{\theta\mapsto|a^\top\theta|\}$ in $L^2(\sigma)$.

For \eqref{eq:s-var}, fix $\|v\|=1$; then $Q^\top v\sim\sigma$, so
$\|v\|_{QU}\overset{d}{=}\tfrac{1}{n\kappa_p}f_U(\theta)$ with $\theta\sim\sigma$
and $f_U(\theta)=\sum_i|u_i^\top\theta|$. Now $\E f_U(\theta)=n\kappa_p$ and
$\E f_U(\theta)^2=\sum_{i,j}\Phi(u_i^\top u_j)=n\Phi(1)+\mathcal{K}(U)=n/p+\mathcal{K}(U)$.
\end{proof}

\subsection{Monte Carlo benchmark}
\label{sec:s-mc}

\begin{proposition*}[Monte Carlo benchmark]
Let $u_1,\dots,u_n$ be i.i.d.\ uniform on $\sph$ and use the same scaling $1/(n\kappa_p)$. Then, for every unit vector $v$,
\[
  \Var\bigl(\|v\|_{U_{\rm MC}}\bigr) \;=\; \frac1n\Bigl(\frac{1}{p\,\kappa_p^2}-1\Bigr)
  \;\xrightarrow[p\to\infty]{}\; \frac{1}{n}\Bigl(\frac\pi2-1\Bigr).
\]
At $p=2$, this reduces to $(\pi^2-8)/(8n)$, the value reported by
\citet{yu2020optimal}; the expression above holds in every dimension.
\end{proposition*}

\begin{proof}
$\Var(|u^\top v|)=\E(u^\top v)^2-\kappa_p^2=1/p-\kappa_p^2$; multiply by
$n/(n\kappa_p)^2$. The limit uses $\kappa_p^2\sim2/(\pi p)$.
\end{proof}

\subsection{\mtfloor\ (variance floor)}
\label{sec:s-floor}

\begin{proposition*}[\mtfloor\ restated]
For every $U\in\R^{p\times n}$ with unit columns,
\begin{equation}
\label{eq:s-floor}
  \mathcal{K}(U) \;=\; \sum_{i\ne j}\Phi\bigl(u_i^\top u_j\bigr)
  \;\ge\; n(n-1)\,\Phi(0) \;=\; \frac{2n(n-1)}{\pi p},
\end{equation}
with equality if and only if $u_i^\top u_j=0$ for every $i\ne j$, which is
attainable if and only if $n\le p$. Consequently, by \eqref{eq:s-var}, every
design and every unit $v$ satisfy
\begin{equation}
\label{eq:s-varfloor}
  \Var_Q\bigl(\|v\|_{QU}\bigr)
  \;\ge\; \frac{n/p + 2n(n-1)/(\pi p)}{n^2\kappa_p^2} \;-\; 1 .
\end{equation}
\end{proposition*}

\begin{proof}
By \eqref{eq:s-phi}, $\Phi'(r)=\tfrac{2}{\pi p}\arcsin r$, which is strictly
negative on $[-1,0)$ and strictly positive on $(0,1]$. Hence $\Phi$ is strictly
decreasing on $[-1,0]$ and strictly increasing on $[0,1]$, so on $[-1,1]$ it
attains its global minimum at $r=0$ and only there, with value
$\Phi(0)=2/(\pi p)$. Each of the $n(n-1)$ ordered pairs $i\ne j$ therefore
contributes at least $\Phi(0)$ to $\mathcal{K}(U)$, which is \eqref{eq:s-floor},
and equality forces $u_i^\top u_j=0$ for every $i\ne j$. A set of $n$
pairwise-orthogonal unit vectors exists in $\R^p$ if and only if $n\le p$.
Substituting \eqref{eq:s-floor} into \eqref{eq:s-var}, which is increasing in
$\mathcal{K}(U)$, gives \eqref{eq:s-varfloor}.
\end{proof}

\begin{remark*}
At $n\le p$ the bound is attained by any orthonormal set, and the resulting
variance is $\bigl[n/p+2n(n-1)/(\pi p)\bigr]/(n^2\kappa_p^2)-1$. Using
$\kappa_p^2\sim2/(\pi p)$ this tends to $(\pi/2-1)/n$ as $p\to\infty$ --- the
same limit as the i.i.d.\ value of Section~\ref{sec:s-mc}. So in high dimension a design is
worth nothing over Monte Carlo until $n$ exceeds $p$.
\end{remark*}

\subsection{Univariate energy as an integrated squared CDF gap}
\label{sec:s-cdf}

\begin{lemma*}[CDF gap]
For univariate $\zeta_1\sim F_1$ and $\zeta_2\sim F_2$ with finite first moments,
\[
  \Ecal_1(\zeta_1,\zeta_2) \;=\; 2\int_{-\infty}^{\infty}\bigl(F_1(z)-F_2(z)\bigr)^2\,dz .
\]
\end{lemma*}

\begin{proof}
For real $a,b$,
$|a-b|=\int_{\R}\bigl(\mathbf 1\{a\le z<b\}+\mathbf 1\{b\le z<a\}\bigr)\,dz$.
Let $\zeta_1,\zeta_2$ be independent with the stated laws. Taking expectations and applying
Tonelli's theorem, which is legitimate because the integrand is nonnegative,
\[
  \E|\zeta_1-\zeta_2| \;=\; \int_{\R}\Bigl[F_1(z)\bigl(1-F_2(z)\bigr)
                            + F_2(z)\bigl(1-F_1(z)\bigr)\Bigr]dz ,
\]
and the finite first moments make the left-hand side, hence the integral,
finite. The same identity with $\zeta_2$ replaced by an independent copy $\zeta_1'$ of $\zeta_1$
gives $\E|\zeta_1-\zeta_1'|=2\int F_1(1-F_1)$, and likewise $\E|\zeta_2-\zeta_2'|=2\int F_2(1-F_2)$.
Therefore
\begin{align*}
  \Ecal_1(\zeta_1,\zeta_2)
  &= 2\,\E|\zeta_1-\zeta_2| - \E|\zeta_1-\zeta_1'| - \E|\zeta_2-\zeta_2'| \\
  &= \int_{\R}\Bigl[2F_1 - 2F_1F_2 + 2F_2 - 2F_1F_2
                    - 2F_1 + 2F_1^2 - 2F_2 + 2F_2^2\Bigr]dz \\
  &= 2\int_{\R}\bigl(F_1-F_2\bigr)^2\,dz ,
\end{align*}
all three integrals being finite, so the cancellation is valid.
\end{proof}

\subsection{\mtnull\ (null limit)}
\label{sec:s-null}

\begin{theorem*}[\mtnull\ restated]
Let $F=G$ have a finite first moment and let the two sample sizes $m_1$ and
$m_2$ tend to infinity. Then
\[
  \frac{m_1m_2}{m_1+m_2}\,\widehat{\Ecal}_U
  \;\xrightarrow{d}\;
  \sum_{j\ge1}\lambda_j Z_j^2, \qquad Z_j \ \text{i.i.d. } N(0,1),
\]
where $\lambda_j=2\nu_j$ and the $\nu_j$ are the eigenvalues, under $F$, of the
distance-induced kernel
$k_U(x,y)=\tfrac12\bigl(\E\|x-X'\|_U+\E\|y-X'\|_U-\|x-y\|_U-\E\|X-X'\|_U\bigr)$
of the surrogate norm.
\end{theorem*}

\begin{proof}
The surrogate \eqref{eq:s-surrogate} embeds isometrically into $\ell_1^n$ by
$x\mapsto C\,(u_1^\top x,\dots,u_n^\top x)$, so $\|\cdot\|_U$ is a semimetric of
negative type. The kernel $k_U$ obtained by centering it at $F$ is then the
distance-induced kernel of $\|\cdot\|_U$, and is positive semidefinite exactly
because $\|\cdot\|_U$ is of negative type
\citep[Lemma~12 and Definition~13]{sejdinovic2013equivalence}. For a kernel so
induced the energy distance and the maximum mean discrepancy agree up to the
factor $2$, $\Ecal_U(F,G)=2\,\mathrm{MMD}^2_{k_U}(F,G)$
\citep[Theorem~22]{sejdinovic2013equivalence}, and the $V$-statistic estimator
$\widehat{\Ecal}_U$ corresponds term by term to the biased MMD estimator of
$k_U$ \citep[eq.~(7.1)]{sejdinovic2013equivalence}.

The moment condition is enough for the spectral theory. Taking $y=x$ in the
definition of $k_U$ gives $k_U(x,x)=\E\|x-X'\|_U-\tfrac12\E\|X-X'\|_U$, so
$\E\,k_U(X,X)=\tfrac12\E\|X-X'\|_U$, which is finite because $F$ has a finite
first moment and $\|\cdot\|_U\le Cn\|\cdot\|$. Hence $k_U$ is trace class on
$L^2(F)$, with $\sum_j\nu_j<\infty$; since $k_U$ is positive semidefinite its
eigenvalues are nonnegative, so $\sum_j\nu_j^2\le(\sum_j\nu_j)^2<\infty$ and
$k_U$ is also Hilbert--Schmidt. Centering at $F$ makes the kernel degenerate,
$\E\bigl[k_U(x,X')\bigr]=0$ for $F$-almost every $x$.

Under $H_0:F=G$ the two-sample $V$-statistic of a degenerate, positive
semidefinite, trace-class kernel has the weighted-$\chi^2$ limit
\begin{equation}
\label{eq:s-mmdnull}
  \frac{m_1m_2}{m_1+m_2}\,\mathrm{MMD}^2_{k_U}
  \;\Longrightarrow\; \sum_{j\ge1}\nu_j Z_j^2,
  \qquad Z_j \ \text{i.i.d. } N(0,1).
\end{equation}
At $m_1=m_2=m$ this is \citet[Theorem~32]{sejdinovic2013equivalence}, where the
factor $m_1m_2/(m_1+m_2)$ reads $m/2$; the trace-class hypothesis there is the
one verified in the previous paragraph, and it is what the $V$-statistic form of
the limit requires, the $U$-statistic form needing only Hilbert--Schmidt.
Unequal sample sizes are covered by \citet[Theorem~12]{gretton2012kernel}, which
gives the $U$-statistic limit
$t\,\mathrm{MMD}^2_u\Rightarrow\sum_j\nu_j\bigl[(\rho_1^{-1/2}a_j-\rho_2^{-1/2}b_j)^2-(\rho_1\rho_2)^{-1}\bigr]$
for $t=m_1+m_2$, $\rho_1=m_1/t$ and $\rho_2=m_2/t$, with $\rho_1$ converging
to a limit in $(0,1)$, and $a_j,b_j$ i.i.d.\ standard normal. Since
$\rho_1^{-1/2}a_j-\rho_2^{-1/2}b_j\sim N\bigl(0,(\rho_1\rho_2)^{-1}\bigr)$ and
$\rho_1\rho_2t=m_1m_2/(m_1+m_2)$, rescaling by that factor turns the statement into
$\tfrac{m_1m_2}{m_1+m_2}\,\mathrm{MMD}^2_u\Rightarrow\sum_j\nu_j(Z_j^2-1)$. The
$V$-statistic exceeds the $U$-statistic by its diagonal terms, whose rescaled
contribution converges to $\sum_j\nu_j$ --- finite exactly because $k_U$ is
trace class --- and adding it back gives \eqref{eq:s-mmdnull}. Multiplying by
the factor $2$ of the energy-to-MMD identity gives the statement with
$\lambda_j=2\nu_j$.

The argument uses only that $\|\cdot\|_U$ is a fixed norm of negative type, so
it applies verbatim to $\|\cdot\|_{QU}$ conditionally on a realized rotation
$Q$, with $k_{QU}$ in place of $k_U$. That is what licenses calibrating
conditionally on $Q$.
\end{proof}

\subsection{\mtnullmoments\ (moments of the limit)}
\label{sec:s-nullmoments}

\begin{proposition*}[\mtnullmoments\ restated]
With $\lambda_j$ as in \mtnull, and $K=-\tfrac12HD_UH$ the centered kernel matrix
built on a reference subsample of size $M$, where
$(D_U)_{k\ell}=\|x_k-x_\ell\|_U$ and $H=I-M^{-1}\mathbf1\mathbf1^\top$,
\[
  \sum_{j}\lambda_j \;=\; \E\|X-X'\|_U
  \;=\; C\sum_{i=1}^{n}\E\bigl|u_i^\top(X-X')\bigr| ,
  \qquad
  \sum_j \lambda_j^2 \;=\; \lim_{M\to\infty}\frac{4\|K\|_F^2}{M^2},
\]
so the mean of the null limit needs no matrix at all: it is the same
$O(nm\log m)$ sorting computation as the statistic itself. The variance of the
limit is $2\sum_j\lambda_j^2$, with $\sum_j\lambda_j^2$ estimated by the
plug-in $4\|K\|_F^2/M^2$ or, with less of its $O(1/M)$ bias, by the
$U$-statistic form
$4\bigl(\|K\|_F^2-\sum_kK_{kk}^2\bigr)/(M(M-1))$.
\end{proposition*}

\begin{proof}
Since $H$ is idempotent, $\tr(HD_UH)=\tr(D_UH)=-M^{-1}\sum_{k,\ell}(D_U)_{k\ell}$,
so $\tr(K)=\tfrac{1}{2M}\sum_{k,\ell}(D_U)_{k\ell}$ and
$\sum_j\lambda_j=2\tr(K)/M=M^{-2}\sum_{k,\ell}(D_U)_{k\ell}$, which is the
$V$-statistic estimate of $\E\|X-X'\|_U$; the decomposition \eqref{eq:s-decomp}
then splits it across directions. For the second, the
eigenvalues $\hat\nu_j$ of $K/M$ converge to the population eigenvalues $\nu_j$
of the centered kernel operator \citep{gretton2012kernel}, and
$\sum_j\hat\nu_j^2=\|K\|_F^2/M^2$, so $4\|K\|_F^2/M^2\to\sum_j\lambda_j^2$
with $\lambda_j=2\nu_j$. At finite $M$ the plug-in carries an $O(1/M)$ bias,
which the $U$-statistic form reduces (check~13 of Table~\ref{tab:s-verify}). The variance of
$\sum_j\lambda_jZ_j^2$ is $\sum_j\lambda_j^2\Var(Z_j^2)=2\sum_j\lambda_j^2$.
\end{proof}

\subsection{The energy-minimizing design algorithm}
\label{sec:s-algdesign}

Algorithm~\ref{alg:s-design} is the procedure by which the main text
computes the base design $U$ (main-text \msecwhichdesign). It minimizes
$\mathcal K(U)=\sum_{i\ne j}\Phi(u_i^\top u_j)$ by Riemannian gradient descent
on the product of spheres $(\sph)^n$, using the closed-form derivative
$\Phi'(r)=\tfrac{2}{\pi p}\arcsin r$ of \mtvariance; each iteration projects
the Euclidean gradient onto the tangent space, takes a step, and renormalizes
every column. The settings used throughout the paper are $L=8$ restarts,
$N_{\mathrm{it}}=4000$ iterations and initial step size $\eta_0=0.5$; the
designs it returns are the ones whose rotational variance
Table~\ref{tab:s-varreduction} records.

\begin{algorithm}[h]
\caption{Energy-minimizing design}
\label{alg:s-design}
\begin{algorithmic}[1]
\Require dimension $p$, design size $n$, initial step size $\eta_0>0$, iterations $N_{\mathrm{it}}$, restarts $L$
\Ensure $U^\star\in\R^{p\times n}$ with unit columns, approximately minimizing $\mathcal{K}$
\State $\mathcal{K}^\star \gets \infty$
\For{$\ell = 1,\dots,L$}
  \State draw $U\in\R^{p\times n}$ with i.i.d.\ $N(0,1)$ entries and normalize each column
  \State $\eta \gets \eta_0$
  \For{$t = 1,\dots,N_{\mathrm{it}}$}
    \State $P \gets U^\top U$, then $P_{ii}\gets0$
      \Comment{Gram matrix of the current design}
    \State $W_{ij} \gets \Phi'(P_{ij}) = \tfrac{2}{\pi p}\arcsin (P_{ij})$, then set $W_{ii}\gets0$
    \State $\nabla \gets 2\,UW$
      \Comment{Euclidean gradient of $\mathcal{K}$; $O(n^2p)$}
    \State $\nabla \gets \nabla - U\operatorname{diag}\bigl(U^\top\nabla\bigr)$
      \Comment{project onto the tangent space of $(\sph)^n$}
    \State $U \gets U - \eta\,\nabla$; normalize each column
    \If{$100 \mid t$ and $\mathcal{K}(U)$ has not decreased since iteration $t-100$}
      \State $\eta \gets 0.6\,\eta$; \textbf{break} if $\eta<10^{-9}$
    \EndIf
  \EndFor
  \If{$\mathcal{K}(U)<\mathcal{K}^\star$}
    \State $\mathcal{K}^\star\gets\mathcal{K}(U)$, \ $U^\star\gets U$
  \EndIf
\EndFor
\State \Return $U^\star$
\end{algorithmic}
\end{algorithm}

\section{Numerical verification}
\label{sec:s-verify}

Every result proved above is checked numerically by code in the accompanying
repository, whose output is archived with it so that the numbers below can be
audited without a rerun. Table~\ref{tab:s-verify} lists the checks and what
each one measures; all pass.

\begin{table}[h]
\centering
\small
\caption{Numerical verification of the results proved above; the check numbers are referred to below.}
\label{tab:s-verify}
\begin{tabular}{llp{7.0cm}}
\toprule
Result & Check & What is checked \\
\midrule
\mtdecomp   & 7, 7b & the decomposition identity holds to twelve decimal places
                       ($0.269074418728$ both sides), and the $\dcov^2$ form
                       likewise ($0.132491847588$) \\
\mtblind    & 8     & the constructed pair gives a projected statistic of
                       magnitude at most $1.5\times10^{-16}$ against exact
                       energy $0.0075$--$0.474$ over five $(p,n)$; the classical
                       $p=n=2$ instance returns exactly $0$ against
                       $2-\sqrt2=0.585786$ \\
\mtunbiased & 9     & $\E_Q[\Ecal_{QU}]$ matches the Euclidean energy distance
                       to a ratio of $1.0001$ \\
\mtvariance & 6     & $\Var_Q=[n/p+\mathcal{K}(U)]/(n\kappa_p)^2-1$ at
                       $(p,n)=(2,6),(3,4),(4,8),(5,5)$ \\
Section~\ref{sec:s-mc} & 5 & the general-$p$ Monte Carlo variance against simulation in
                       $p=2,3,5,10,50$, and its reduction to
                       $(\pi^2-8)/8=0.233701$ at $p=2$ \\
\mtfloor    & 14    & $\mathcal{K}(U)\ge n(n-1)\Phi(0)$ never violated over $200$
                       i.i.d.\ designs and the energy-minimizing design at each
                       of six $(p,n)$; attained to machine precision at $n=p$
                       and strictly slack at $n>p$ \\
Section~\ref{sec:s-cdf} & 13 & $\Ecal_1(\zeta_1,\zeta_2)=2\int(F_1-F_2)^2\,dz$ to six significant
                       figures ($0.127418$) \\
\mtnull     & 13    & realized level at the theoretical cutoffs tracks the
                       nominal level: $0.097$, $0.044$, $0.022$ against
                       $0.10$, $0.05$, $0.02$ \\
\mtnullmoments & 13 & $\sum_j\lambda_j=\E\|X-X'\|_U$ agrees to nine significant
                       figures across the eigenvalue, matrix and sort routes
                       ($3.85709553$); the $U$-statistic variance is closer to
                       the large-$M$ value than the $V$-statistic one \\
\mtsignblind & 15, 16 & Tyler's estimator reaches its own fixed point to a
                       relative $10^{-10}$ at $p=5,15$, so the standardization
                       is the intended one; and both the mean spatial sign and
                       the mean spatial rank stay at their in-control noise
                       floor under a correlation-only fault ($1.14\times$,
                       $1.16\times$) and under a pure variance fault
                       ($0.93\times$, $0.98\times$), while a mean shift lifts
                       them to $13.4\times$ and $4.0\times$ that floor, in a draw at
                       $p=30$ separate from that of Table~\ref{tab:signal},
                       which measures the same ratios at $200{,}000$
                       observations \\
\bottomrule
\end{tabular}
\end{table}

\mtcache\ carries no separate check: it is a one-line probability bound whose
only ingredient --- that a single rotation can be blind with positive
probability --- is what check~8 exhibits.

Table~\ref{tab:s-varreduction} records at full precision the design quality
underlying \mtabvar\ of the main text.

\begin{table}[h]
\centering
\caption{Check 10: variance of the rotated estimator under an energy-minimizing
design against i.i.d.\ directions at the same budget $n$.}
\label{tab:s-varreduction}
\begin{tabular}{rrrrr}
\toprule
$p$ & $n$ & design & i.i.d. & reduction \\
\midrule
$2$ & $8$  & $3.327\times10^{-5}$ & $2.921\times10^{-2}$ & $877.94\times$ \\
$3$ & $8$  & $9.499\times10^{-4}$ & $4.167\times10^{-2}$ & $43.86\times$ \\
$3$ & $12$ & $2.886\times10^{-4}$ & $2.778\times10^{-2}$ & $96.24\times$ \\
$4$ & $12$ & $8.965\times10^{-4}$ & $3.233\times10^{-2}$ & $36.06\times$ \\
$5$ & $15$ & $1.061\times10^{-3}$ & $2.815\times10^{-2}$ & $26.53\times$ \\
$8$ & $24$ & $1.426\times10^{-3}$ & $1.983\times10^{-2}$ & $13.91\times$ \\
\bottomrule
\end{tabular}
\end{table}

\section{Simulation study: protocols and additional results}
\label{sec:s-sim}

This section carries the settings and secondary results behind
\msecsim\ of the main text.

\subsection{Power and blindness}

The tests in \mfigpower\ are level-$0.05$ permutation tests over $400$
replications with $199$ permutations each. Panel~(a) uses the constructed pair
of \mtblind\ at $p=4$, $n=6$, for which $\Ecal(F,G)=0.0298$ and
$\Ecal_U(F,G)=4.4\times10^{-17}$; the fixed design rejects at $0.058, 0.052,
0.068, 0.050, 0.052$ for $m=50,\dots,800$. Panel~(b) is a correlation-only
change at $p=10$, $n=16$, on which the coordinate design rejects at $0.050,
0.033, 0.043, 0.043, 0.050$ across $m=100,\dots,1600$; the fixed
energy-minimizing design is not blind here, only the coordinate-aligned one is,
which is why the coordinate design is presented as the realistic failure mode.
Panel~(c) is a mean shift of size $\delta$ at a matched budget; at
$\delta=0.5$ the exact statistic rejects at $0.943$, the fixed energy design
at $0.938$, the rotated design at $0.943$ and i.i.d.\ directions at $0.770$,
and all four hold their size at $\delta=0$.

The ``i.i.d.\ directions'' curve in panel~(a) is not a fixed design, because a
fresh set is drawn for each replication. That is why it escapes the blind
spot, and it is the same mechanism as random rotation. A set of i.i.d.\
directions drawn once and then reused is a fixed design and inherits
\mtblind\ like any other.

\subsection{Streaming distribution-shift monitoring}
\label{sec:s-app}

The setting of \msecapp\ is a process with $p=30$ correlated sensors sampled
at high frequency, a Phase-I reference $X_0$ of size $m_0=1500$, and a window
of width $w$ tested at every step against $X_0$. Recomputing the exact energy
statistic at each step costs $O(m_0wp)$; with $m_0=10^5$, $w=100$ and $p=30$
that is $10^7$ distances, or $3\times10^8$ coordinate operations, per update,
which the projected chart reduces to $O(nw(p+\log m_0))$.

The three fault types are a mean shift in a subset of sensors, a variance
inflation in the same subset, and a change in the cross-correlation matrix
that leaves every univariate marginal exactly unchanged. For the third, the
population projected statistic of any coordinate-aligned design is exactly
zero by \mtdecomp, which we confirm numerically: at $m=40{,}000$ per sample the
coordinate design returns $3.3\times10^{-4}$ against $3.6\times10^{-4}$ for
two in-control samples, pure noise, while an energy-minimizing design returns
$8.9\times10^{-3}$, a factor of $25$ larger.

A blind chart alarms through dispersion rather than signal. Under the
correlation-only fault the chart statistic of the coordinate design has an
unchanged mean but an inflated sampling variance, $0.0142\to0.0183$ at
$w=100$, a factor of $1.29$, so it exceeds a fixed control limit more often
than it should. That mechanism does not sharpen as more data arrive, which
yields a falsifiable prediction: as the window widens, charts with a
first-order signal have $\ARL_1\to1$, whereas the blind chart's $\ARL_1$
plateaus. Over $w=50,100,200,400$ the exact chart runs $9.8, 5.6, 2.4, 1.0$
and the rotated design $12.7, 7.2, 3.2, 1.3$, while the coordinate design
sits at $17.6, 18.8, 18.9, 23.1$ and Hotelling's $T^2$ never leaves the range
$231$--$500$, since the fault moves no mean.

The permutation test does not show this effect, and the reason is the
calibration rule. In \mfigpower(b) the same coordinate design on the same
fault sits at or below the nominal level $0.05$, whereas as a chart it alarms
roughly three times more often than it should. A permutation test
recalibrates conditionally on the pooled sample, so a change in the dispersion
of the statistic moves the null reference distribution by the same amount and
cancels; a control chart compares against a limit fixed in Phase~I, so it does
not cancel.

At $w=200$, in the fault-panel run, which is separate from the width sweep
above and puts the rotated design at $3.1$ rather than $3.2$, the ordering on
the correlation-only fault is exact $2.4$, rotated design $3.1$, i.i.d.\ directions $4.7$, fixed energy design $8.0$, coordinate
design $18.9$, Hotelling $333$. On the mean shift every energy-based chart
alarms almost immediately ($\ARL_1\approx1.1$). On the variance fault the
coordinate design is the best at $1.7$, ahead of the fixed energy design at
$9.6$ and the exact chart at $14.2$; and on the correlation-only fault i.i.d.\
directions ($4.7$) beat the fixed energy-minimizing design ($8.0$). Alignment
with the particular alternative matters at least as much as the variance
criterion.

Each chart is calibrated on $6000$ in-control windows to a nominal
$\ARL_0=50$ and validated on $3000$ more; the realized in-control values span
$41$ to $70$. The separation in \mfigmon(a) is a factor of $20$ and is
unaffected by this, but the finer distinctions in \mfigmon(b) should be read
with that calibration uncertainty in mind. Re-drawing $Q$ at every update
injects rotation noise into the chart statistic, so on faults that a fixed
design can already see the rotated chart is somewhat slower to alarm;
averaging over $n_{\mathrm{rot}}$ rotations, or refreshing $Q$ every $\tau$
updates, trades this noise back against cost.

The cost panel \mfigmon(c) reports one chart update with the reference
projections cached: $21.4$\,ms for the fixed design at $m_0=5\times10^5$ against
$5.0$\,s for the exact chart, a factor of $232$; $99$ at $m_0=10^5$ and $2$ at
$m_0=10^3$. A rotated design that re-sorts at every update costs $1.7$\,s at
$m_0=5\times10^5$ and recovers only a factor of $2.9$.

\subsection{Calibration from the null distribution}
\label{sec:s-nullcalib}

\mtnull\ and \mtnullmoments\ make a fixed control limit computable from the
reference sample alone. Whether that is advisable depends on two things a
theorem cannot settle: which approximation to the weighted-$\chi^2$ limit to
use, and whether the resulting calibration is better than simulating
in-control windows.

There are two natural approximations: a \emph{spectral} one, which simulates
$\sum_j\lambda_j Z_j^2$ from the estimated spectrum and costs one $O(M^3)$
eigendecomposition, and a \emph{Gamma} one, which matches the two moments of
\mtnullmoments\ and needs only traces. One subtlety decides which to use. The
natural plug-in for $\sum_j\lambda_j^2$ is $4\|K\|_F^2/M^2$, but this includes
the diagonal terms $k_U(x,x)^2$, which are not part of $\E[k_U(X,X')^2]$. They
inflate the variance by $O(1/M)$ and make the resulting limits conservative.
Excluding them, i.e.\ using the $U$-statistic form
$4\bigl(\|K\|_F^2-\sum_k K_{kk}^2\bigr)/(M(M-1))$, removes essentially all of
the bias. At $p=30$, $n=24$, $w=100$ the realized type-I error at a nominal
$0.02$ is then $0.023$--$0.025$ for $M$ anywhere from $300$ to $2500$, whereas
the spectral route, whose sample eigenvalues carry the same upward bias in a
form that cannot be corrected this way, gives $0.014$ at $M=300$ and only
reaches $0.021$ at $M=2500$.\footnote{The natural analog of the $U$-statistic
fix for the spectral route, zeroing the Gram diagonal before the
eigendecomposition, does not work: it destroys positive semidefiniteness and
the realized level degrades to $0.47$ at $M=300$.} We therefore recommend the
Gamma route with the $U$-statistic variance, which is also the less expensive
of the two, and use $M=2500$ for the spectral route when an exact-shaped null
is wanted. At $p=8$, $n=16$ with $M=1200$ the spectral cutoffs give realized
errors $0.106, 0.053, 0.017, 0.008$ against nominal $0.10, 0.05, 0.02, 0.01$.

\begin{figure}[t]
\centering
\includegraphics[width=\textwidth]{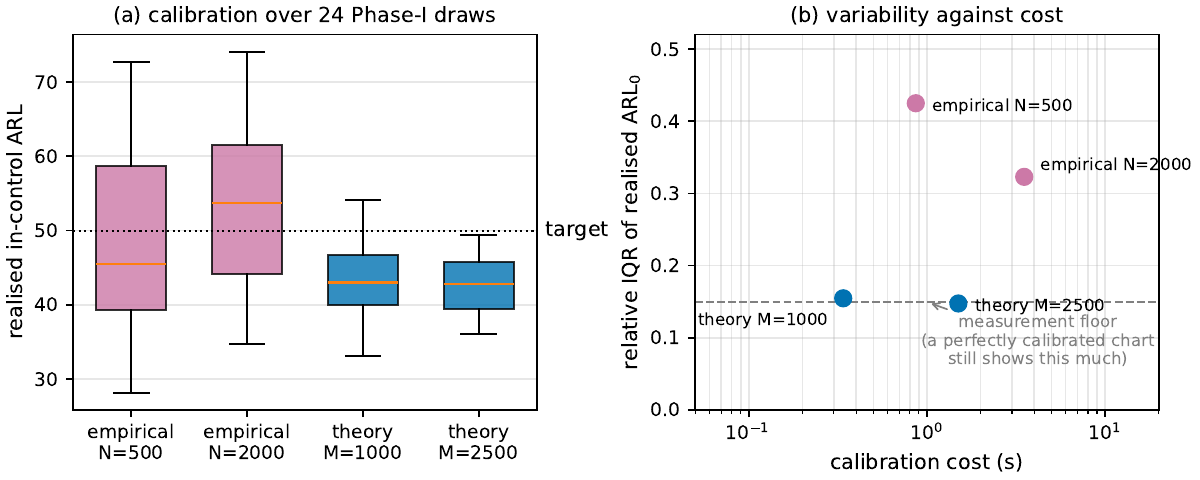}
\caption{Calibrating a chart from the null theory rather than from simulated
in-control windows. The four routes set the control limit from $N=500$ or
$N=2000$ simulated in-control windows (empirical), or from a Gamma fit to the
two moments of the null limit, with the second moment computed on a reference
subsample of size $M=1000$ or $M=2500$ (theory). (a) Realized in-control
$\ARL$ over $24$ Phase-I draws. (b) Variability against cost; the dashed line
is the spread a perfectly calibrated chart would still show, given that the
realized $\ARL$ is itself measured from $N_{\mathrm{eval}}=4000$ Bernoulli
windows.}
\label{fig:nulldist}
\end{figure}

Figure~\ref{fig:nulldist} compares the routes in the setting of \msecapp:
$p=30$, $n=24$, $w=100$, $m_0=4000$, target $\ARL_0=50$, over $24$ independent
Phase-I draws. The realized $\ARL$ is itself estimated from
$N_{\mathrm{eval}}=4000$ windows, so even a perfect calibration shows a
relative interquartile range (IQR) of
$1.349\sqrt{(1-q)/(q N_{\mathrm{eval}})}=0.149$, where $q=1/\ARL_0=1/50$ is
the per-window alarm probability. Table~\ref{tab:s-calib} reports each route
against that floor, writing $N$ for the number of in-control windows simulated
by the empirical route and $M$ for the reference subsample size used by the
theory route.

\begin{table}[t]
\centering
\caption{Calibration from the null distribution against simulated in-control
windows, $p=30$, $n=24$, $w=100$, $m_0=4000$, target $\ARL_0=50$, $24$ Phase-I
draws. The measurement floor for the relative IQR is $0.149$.}
\label{tab:s-calib}
\begin{tabular}{lrrrr}
\toprule
calibration & median $\ARL_0$ & rel.\ IQR & $\times$ floor & cost \\
\midrule
empirical, $N=500$   & $45.5$ & $0.425$ & $2.85$ & $0.86$\,s \\
empirical, $N=2000$  & $53.7$ & $0.323$ & $2.16$ & $3.51$\,s \\
theory (Gamma), $M=1000$ & $43.0$ & $0.155$ & $1.04$ & $0.34$\,s \\
theory (Gamma), $M=2500$ & $42.8$ & $0.147$ & $0.99$ & $1.50$\,s \\
\bottomrule
\end{tabular}
\end{table}

The theory's variability is at the measurement floor, while the empirical
baselines add two to three times the floor at two to ten times the cost. The
gain comes at the price of a bias: the theory-calibrated charts realize a
median $\ARL_0$ near $43$ against a target of $50$, a $14\%$ shortfall
matching the $0.023$-against-$0.020$ level noted above, whereas the expensive
empirical baseline is nearly unbiased at $53.7$. The bias is a stable
multiplicative factor rather than noise, so a practitioner who needs
$\ARL_0=50$ should target a nominal $58$, or use the spectral route, which errs
in the opposite direction. Two caveats apply. First, we have not established
that the factor is stable across $p$, $n$ and $F$, and it should not be used
without such a check. Second, the comparison is generous to the empirical
baseline: our calibration routine draws in-control windows by generating
fresh data from the true process, whereas a practitioner has only the Phase-I
reference and must resample windows from it, which adds error the baseline is
never charged for. The theory arm uses the reference alone.

\subsection{Competitor configurations and additional comparisons}
\label{sec:s-competitors}

The comparison of \mtabcomp\ runs every chart at the settings of \msecapp,
$p=30$, $n=24$, $m_0=1500$, $w=200$, $\ARL_0=50$, calibrated identically from
the same $2000$ in-control windows and evaluated on the same $1000$ draws per
fault.

Each competitor is given its best available configuration rather than a
default, and the sweeps are recorded in the accompanying repository.
For the spatial-sign EWMA we tried $\lambda\in\{0.05,0.1,0.2,0.5\}$ against
both the terminal and the running-maximum window summary; we report
$\lambda=0.1$ with the maximum, and no point on that grid reached $0.16$ power
against the correlation fault. The edge count uses $k=10$, the best of
$k\in\{1,3,5,10\}$; correlation power is $1.000$ at every $k$, and $k=10$ is the
strongest of them on the other two faults. For the MMD we keep the median
heuristic, which is a rule rather than a tuning, and note that it is not the
bandwidth that suits this competitor best: at half the median it reaches
$1.000$, $0.892$ and $0.805$ across the three faults, better than what is
reported on two of them, and at a quarter of the median correlation power is
$1.000$ and mean-shift power $0.777$. That trade has to be made before the
fault is seen, which is the reason for holding this competitor to the rule
rather than to its best setting.

The sign and rank families have no first-order signal against symmetric
faults, as \mtsignblind\ predicts. Table~\ref{tab:signal} measures their
population statistics at $200{,}000$ observations: under the correlation-only
fault and under the pure variance fault both sit within $0.001$ of their
in-control values, while the mean shift, which breaks the symmetry, moves them
by $24$ and $5$ times the in-control level respectively. This holds for every
fixed standardization $A$ and every $\lambda$, so no tuning of these charts can
recover a signal that is not there.

\begin{table}[t]
\centering
\caption{Population signal of the two nonparametric families, measured at
$200{,}000$ observations ($p=30$). $\|\E S\|$ is the norm of the mean spatial
sign about the in-control center, $\|\E S(X-X')\|$ its spatial-rank analog.
Values equal to the in-control row mean the chart has no first-order signal
against that fault, as \mtsignblind\ requires.}
\label{tab:signal}
\begin{tabular}{lcc}
\toprule
 & mean spatial sign & mean spatial rank \\
\midrule
in control                        & $0.0033$ & $0.0131$ \\
correlation-only, $\delta=0.30$   & $0.0034$ & $0.0125$ \\
variance, $\delta=0.40$           & $0.0034$ & $0.0131$ \\
mean shift, $\delta=0.30$         & $0.0802$ & $0.0676$ \\
\bottomrule
\end{tabular}
\end{table}

Cost against reference size is in Table~\ref{tab:cost}, and power at a fixed
per-update budget in Table~\ref{tab:budget}. A full-reference MMD costs
$5827$\,ms per update at $m_0=10^6$ against the projected chart's $11$\,ms,
with an $O(m_0^2p)$ setup constant that we could not compute at that size. No
practitioner would run a full-reference MMD, however; they would subsample,
and subsampling costs it little on this fault: at $m_0=200{,}000$ a Gaussian
MMD against a $2000$-point subsample, $1\%$ of the reference, still
reaches $0.967$ against the projected chart's $0.369$ on the full reference,
at $10.5$\,ms against $6.0$. There is no crossover in power on this fault. What
the discarded $99\%$ costs the subsampled charts is a question about the
precision of their control limits rather than about their power against a
large fault, and we have not measured it for them; \msecnullcalib\ of the
main text measures it only for the chart proposed here.

\begin{table}[t]
\centering
\caption{Milliseconds per chart update against reference size, $p=30$, $w=200$,
mean of $20$ updates. Rows above the rule grow with $m_0$; rows below are flat
in $m_0$ by construction, because they use a fixed subsample, and their spread
across columns is measurement noise. $\dagger$: the $O(m_0^2p)$ one-off
reference constant is not computable in our budget at this size, so it was set
to zero rather than evaluated, as in Section~\ref{sec:s-metrocomp}. It is
an additive constant, so it shifts every window's statistic by the same amount
and changes no alarm decision once the chart is calibrated; what it does
change is whether the chart can be built, and at these two sizes it cannot.}
\label{tab:cost}
\begin{tabular}{lrrrr}
\toprule
& \multicolumn{4}{c}{reference size $m_0$} \\
\cmidrule(lr){2-5}
chart & $10^3$ & $10^4$ & $10^5$ & $10^6$ \\
\midrule
exact energy                  & $5.3$ & $41.2$ & $428^\dagger$ & $4177^\dagger$ \\
kernel MMD, full reference    & $7.5$ & $72.9$ & $701^\dagger$ & $5827^\dagger$ \\
\midrule
projected, cached rotations   & $2.3$ & $2.2$  & $7.7$  & $11.1$ \\
kernel MMD, $2000$ subsample  & $8.1$ & $15.2$ & $14.1$ & $9.3$ \\
edge count, $500$ subsample   & $21.0$& $22.2$ & $20.9$ & $10.7$ \\
spatial-sign EWMA             & $1.8$ & $1.8$  & $1.1$  & $0.9$ \\
\bottomrule
\end{tabular}
\end{table}

\begin{table}[t]
\centering
\caption{Power at $m_0=200{,}000$, where the exact chart cannot be built and the
omnibus charts cannot use the reference: each is held to the subsample its
per-update budget allows, while the projected chart uses all of it. Same
$p=30$, $w=200$, $\ARL_0=50$ and calibration as \mtabcomp\ of the main text.
The subsampled MMD keeps its advantage, so the case for the projected chart
here is not power.}
\label{tab:budget}
\begin{tabular}{lrrrr}
\toprule
 & & \multicolumn{3}{c}{power} \\
\cmidrule(lr){3-5}
chart & ms/update & correlation & mean & variance \\
\midrule
rotated design, full reference    & $6.0$  & $0.369$ & $0.859$ & $0.151$ \\
spatial-sign EWMA, full reference & $0.9$  & $0.126$ & $0.113$ & $0.031$ \\
kernel MMD, $2000$ subsample      & $10.5$ & $0.967$ & $0.915$ & $0.429$ \\
kernel MMD, $10{,}000$ subsample  & $46.9$ & $0.988$ & $0.936$ & $0.627$ \\
edge count, $500$ subsample       & $14.1$ & $1.000$ & $0.204$ & $0.839$ \\
\bottomrule
\end{tabular}
\end{table}

Three things separate the energy route from the kernel route. It is
an energy statistic, so \mtdecomp\ applies and the same object yields the
screening diagnostic, which costs a sort; we know of no kernel analog at
$O(pm\log m)$. Its null law is available in closed form from the reference
alone (\mtnull), whereas every kernel and graph chart here had to be
calibrated by simulation. And it has no bandwidth, which matters: the
tuning sweep records the MMD's correlation-fault power running from $1.000$ to $0.178$ as the bandwidth sweeps from a quarter
of the median heuristic to four times it, while its mean-shift power moves the
other way. The design parameters $n$ and $R$ carry no such risk: by
\mtunbiased\ and \mtcache\ they trade variance and blindness probability, not
which alternatives are visible. The constructive reading of the kernel gap is
that the kernel, not the projection, is the binding constraint on power, which
makes the $\alpha$-energy of Section~\ref{sec:s-alpha} the natural place to
look next, at the cost in computation and in the split across directions
that section describes.

\section{Tennessee Eastman: protocol and additional results}
\label{sec:s-tep}

\subsection{Per-fault results}
\label{sec:s-tepfaults}

\begin{figure}[htbp]
\centering
\includegraphics[width=\textwidth]{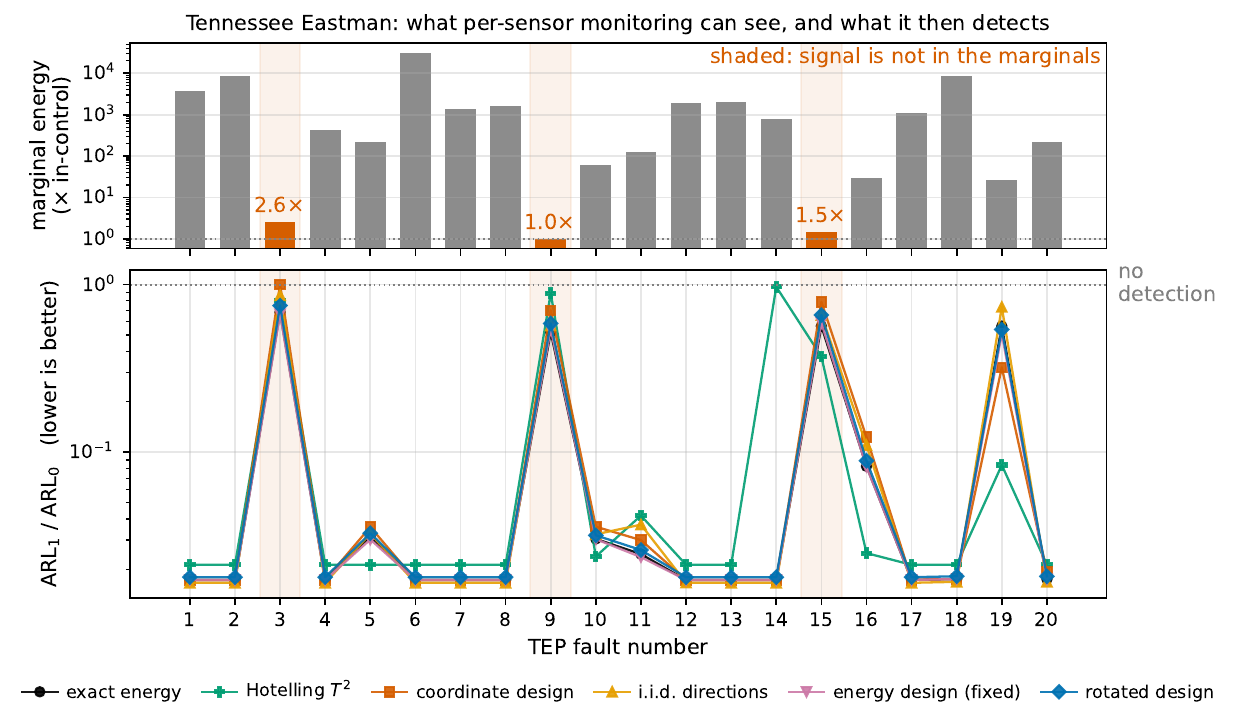}
\caption{Tennessee Eastman, all twenty faults. Top: the coordinate-marginal
energy $\sum_i\Ecal_1$, as a multiple of its in-control value; the three
faults whose signal is not in the marginals are marked. Bottom: detection, as
each chart's $\ARL_1$ divided by its own realized $\ARL_0$, so that
calibration scatter cancels; $1$ means no detection above the false-alarm
rate. The charts are the exact Euclidean energy chart (exact energy),
Hotelling's $T^2$, and the projected energy chart along the coordinate
directions, which is per-sensor monitoring (coordinate design), along
directions drawn uniformly at random once and kept (i.i.d.\ directions),
along the energy-minimizing design without rotation (energy design, fixed),
and along that design under a Haar rotation, the proposed chart (rotated
design). The faults that are quiet in the top panel are exactly the faults on
which every chart struggles and the coordinate design fails outright.
Fault~$14$ shows the reverse comparison: every energy chart alarms
immediately while Hotelling's $T^2$ does not.}
\label{fig:tep}
\end{figure}

Table~\ref{tab:tepmarginal} reports the screening diagnostic of
\msectepdiag\ of the main text for each of the twenty faults, and
Figure~\ref{fig:tep} the detection of every chart on every fault under the
protocol of \msectepresults. The faults on which Hotelling's $T^2$ beats the
energy charts, and the one on which every energy chart beats it, are taken up
in Section~\ref{sec:s-tepother}.

\begin{table}[htbp]
\centering
\caption{Coordinate-marginal energy $\sum_i\Ecal_1$ for each TEP fault, as a
multiple of its in-control value. Bold entries are the three faults for which
the marginal signal is within a factor of three of pure noise. They are exactly
the faults the process-monitoring literature calls hard.}
\label{tab:tepmarginal}
\begin{tabular}{lrrrrrrrrrr}
\toprule
fault & 1 & 2 & 3 & 4 & 5 & 6 & 7 & 8 & 9 & 10 \\
$\times$ null & 3653 & 8583 & \textbf{2.6} & 437 & 213 & 31529 & 1389 & 1595 & \textbf{1.0} & 60 \\
\midrule
fault & 11 & 12 & 13 & 14 & 15 & 16 & 17 & 18 & 19 & 20 \\
$\times$ null & 127 & 1945 & 1987 & 779 & \textbf{1.5} & 30 & 1124 & 8469 & 27 & 218 \\
\bottomrule
\end{tabular}
\end{table}

\subsection{Data and preprocessing}

The simulation archive of \citet{rieth2017additional} (Harvard Dataverse,
\texttt{doi:10.7910/DVN/6C3JR1}) has $p=52$ variables
sampled every three minutes, $500$ fault-free runs of $500$ samples, and $500$
further runs for each of $20$ fault modes, with the fault introduced after one
simulated hour. Runs, not rows, are the independent unit: the Phase-I
reference is fault-free runs $1$--$300$, calibration uses runs $301$--$500$,
and every evaluation window is a contiguous block inside a single run, so the
serial dependence the chart will face is present in both.

Standardization by the in-control mean and standard deviation is not
cosmetic. TEP variables sit at levels such as $120.4$ with standard deviations
near $0.18$, so a single-precision array retains only about three significant
digits of signal, and accumulating a mean over tens of thousands of such rows
in single precision produces errors exceeding a standard deviation for the
tightest variables. In our first pass this manufactured an apparent $1.3$-sd
shift in one variable, present identically under all twenty faults, which
vanished to $0.0009$ sd when the same quantity was recomputed in double
precision. Standardizing first puts every value at $O(1)$, where the issue
disappears. Pre-onset samples are discarded because they are a start-up
transient: by the screening diagnostic they sit $88$ times further from the
reference than two disjoint in-control samples sit from each other.

\subsection{Results that favor other charts}
\label{sec:s-tepother}

Three observations qualify the comparison in \msectepresults\ of the main
text. First, at $w=100$ eleven of the twenty faults are detected within a
single window by every chart, so most of the benchmark carries no information
about the comparison. Second, the three hard faults are hard for everything:
even the exact chart only reaches $\ARL_1/\ARL_0\approx0.5$--$0.7$, and with
$1500$ replications the standard error on those figures is about $16\%$, so
individual pairwise gaps among the energy charts are not separately
significant. Third, Hotelling's $T^2$ is better than every energy chart on
faults $15$, $16$ and $19$, decisively so on $19$ ($0.08$ against $0.57$),
because these faults act through a small mean shift in a low-variance
direction, which a Mahalanobis chart is built to find; on fault $14$ the
position reverses, with every energy chart alarming immediately ($0.02$) while
$T^2$ does not detect ($0.97$).

The gap on faults $3$, $9$ and $15$ is not an artifact of the energy distance
not being affine invariant. Whitening by the in-control covariance leaves
those three the quietest of the twenty by more than an order of magnitude: $2.6\times$,
$1.0\times$ and $1.5\times$ the in-control level before whitening and
$6.2\times$, $1.0\times$ and $2.8\times$ after, while the next quietest fault
sits at $202\times$ and fault~$19$ moves from $27\times$ to $414\times$. The
in-control covariance has condition number $1.8\times10^8$, so whitening is in
any case numerically delicate here.

\subsection{The window-width diagnostic under serial dependence}
\label{sec:s-tepsweep}

We ran the window-width diagnostic of \msecapp\ on the three quiet faults,
expecting the separation it produced on simulated data: charts with a
first-order signal driving $\ARL_1/\ARL_0$ down as $w$ grows, the blind one
flat. It does not appear. Over $w=50,100,200,400$ the coordinate design
improves much as the others do, on fault~$3$ running $0.91, 0.89, 1.05, 0.62$
against $0.86, 0.79, 1.00, 0.64$ for the exact chart, and on fault~$15$ at
$w=400$ it is marginally better than the exact chart ($0.48$ against $0.55$).
Three causes, all measurable, account for the outcome.

First, the diagnostic assumes within-window independence, and TEP is far
from independent. The integrated autocorrelation time across the $52$
variables has median $5.8$ and maximum $40.7$, so even $w=400$ carries roughly
$70$ effective observations for a typical variable and $10$ for the worst.
Widening the window adds much less information than it appears to, which is
the regime in which the argument behind the diagnostic fails.

Second, TEP's quiet faults are nearly blind, not exactly blind. The
population statistic of a coordinate design vanishes identically only when the
projected marginals agree exactly. Here the marginal energies are $2.6$, $1.0$
and $1.5$ times the in-control level, so a genuine plateau is predicted only
for fault~$9$, whose coordinate-design ratios are $1.09, 1.12, 1.03$ for $w$
up to $200$, i.e.\ no detection, before falling at $w=400$. A nearly blind
chart detects eventually; only an exactly blind one never does.

Third, the effect is comparable to the calibration noise. The realized
$\ARL_0$ moves by $10$--$15\%$ across widths, against differences of the same
order.

What Tennessee Eastman establishes is therefore that the marginal diagnostic
identifies the known-hard faults without tuning, that designed projections
reproduce the exact chart to $1.5\%$, and that they do so more than fifty
times faster. It cannot separate blind from merely weak, and the main text
does not claim that it does.

\subsection{Nonparametric alternatives on plant data}
\label{sec:s-tepcomp}

The protocol is that of \msectepresults\ of the main text, with the same
reference, the same contiguous-block windows drawn inside a single run, the
same $\ARL_0=50$ target, $4000$ calibration and $1500$ evaluation windows,
and with the competitors added and a cached-rotation chart included alongside the
fresh-rotation one. Table~\ref{tab:tepcomp} reports the three faults the
screening diagnostic flags, together with faults $14$ and $19$, which separate
the charts in the opposite direction. Of the remaining fifteen, every chart in
the table detects each within about five windows, so they carry no information
about the comparison.

\begin{table}[t]
\centering
\small
\caption{Tennessee Eastman, $\ARL_1$ on the three marginally quiet faults
(lower is better), with the realized in-control $\ARL_0$ against a target of
$50$ and the cost of one update in a separate timing run at $m_0=10^4$.
Faults $14$ and $19$ are included
because they separate the charts in the opposite direction. Differences of a few
units are not meaningful at this $\ARL_0$ spread; the fault-$14$, $15$ and $19$
columns are.
$\ge\!1500$ is censored: no alarm in any of the $1500$ evaluation windows.}
\label{tab:tepcomp}
\begin{tabular}{lrrrrrrr}
\toprule
chart & $\ARL_0$ & ms & fault 3 & fault 9 & fault 15 & fault 14 & fault 19 \\
\midrule
exact energy          & $57.7$ & $47.9$ & $39.5$ & $30.0$ & $32.6$ & $1.0$ & $33.3$ \\
rotated design        & $53.6$ & $57.8$ & $40.5$ & $31.2$ & $34.9$ & $1.0$ & $31.2$ \\
rotated, cache $R=8$  & $62.5$ & $7.9$  & $37.5$ & $30.0$ & $35.7$ & $1.0$ & $34.1$ \\
\midrule
spatial-sign EWMA     & $41.7$ & $1.2$  & $\mathbf{25.9}$ & $26.3$ & $10.2$ & $\ge\!1500$ & $4.9$ \\
anti-rank             & $44.1$ & $0.3$  & $27.8$ & $\mathbf{21.4}$ & $\mathbf{8.1}$ & $1.0$ & $\mathbf{1.0}$ \\
\midrule
kernel MMD            & $50.0$ & $11.4$ & $32.6$ & $30.6$ & $35.7$ & $1.0$ & $25.9$ \\
graph edge count      & $42.9$ & $27.6$ & $39.5$ & $28.3$ & $27.3$ & $1.0$ & $115.4$ \\
\bottomrule
\end{tabular}
\end{table}

The MMD's simulated advantage is absent. On faults $3$, $9$ and $15$ it
returns $32.6$, $30.6$ and $35.7$ against the exact energy chart's $39.5$,
$30.0$ and $32.6$, indistinguishable on data where the fault is a real process
upset rather than a Gaussian correlation shift. Neither result generalizes,
and a simulated dependence fault is a weak guide to which statistic to deploy.

The rank-based charts are the ones that separate. On fault $15$ the anti-rank
chart returns $8.1$ and the spatial-sign chart $10.2$, against $27$ to $36$
for every omnibus chart in the table, and on fault $19$ the anti-rank chart
detects within one window against $26$ to $115$ for the omnibus charts. That
is too large to be the calibration spread, and it agrees with the finding of
\msectepresults\ that on fault $15$ Hotelling's $T^2$ also beats every energy
chart. Fault $15$ is one that the energy family handles poorly, and both a
parametric mean chart and a rank chart find what it misses; it is also the
pattern of the simulated variance fault, where the anti-rank statistic was
the best chart in the study at $0.994$, because inflating the scale of a few
sensors is exactly what makes those sensors extreme within an observation,
which is the only thing a cross-component rank sees.

The blindness of the sign chart is not hypothetical. On fault $14$ the
spatial-sign chart raises no alarm in $1500$ windows while every other chart
in the table detects within one. A chart that cannot see a change preserving
central symmetry (\mtsignblind) will occasionally meet one, and this is what
that looks like on a real plant: not degraded performance, but none.

Two smaller observations. The rotation cache has no detection cost, $37.5$,
$30.0$, $35.7$ against the fresh-rotation chart's $40.5$, $31.2$, $34.9$,
while cutting the update from $57.8$\,ms to $7.9$\,ms, which is \mtcache\
working on real data. And the realized $\ARL_0$ spread of $41.7$ to $62.5$, at
a common target of $50$ and $4000$ calibration windows, is the same
empirical-calibration noise that \msecnullcalib\ quantifies; it is why only
the fault $14$, $15$ and $19$ columns are read as decisive, where the gaps are
an order of magnitude rather than a few units.

\section{MetroPT-3: protocol and additional results}
\label{sec:s-metro}

\subsection{Per-leak results}
\label{sec:s-metroleaks}

Table~\ref{tab:metro} lists the four reported leaks with the screening
diagnostic of the main text and the detection delay of each chart. Leaks $2$
and $3$ are detected immediately by every chart; on leak~$1$ the designed
energy charts alarm after five to seven updates, i.i.d.\ directions after
$22$, and $T^2$ at once; on leak~$4$ no energy chart alarms during the
reported period while $T^2$ alarms after twelve updates.

\begin{table}[htbp]
\centering
\small
\caption{MetroPT-3. The four reported air leaks, the marginal screening
statistic $\sum_i\Ecal_1$ as a multiple of its in-control value, and the
detection delay of each chart in two-minute updates from the reported start
($\dagger$ = never alarms while the reported period lasts). Charts are
calibrated to a nominal $0.01$ on fault-free windows preceding the first leak.}
\label{tab:metro}
\begin{tabular}{lrrrrrrr}
\toprule
& & \multicolumn{6}{c}{detection delay (updates)} \\
\cmidrule(lr){3-8}
leak & screen & exact & energy & rotated & i.i.d. & coord. & Hotelling \\
\midrule
1 \ 18 Apr        & $36.6\times$ & $6$ & $5$ & $6$ & $22$ & $7$ & $0$ \\
2 \ 29--30 May    & $38.2\times$ & $0$ & $0$ & $0$ & $0$  & $0$ & $0$ \\
3 \ 5--7 Jun      & $40.1\times$ & $0$ & $0$ & $0$ & $0$  & $0$ & $0$ \\
4 \ 15 Jul        & $28.1\times$ & $\dagger$ & $\dagger$ & $\dagger$ & $\dagger$ & $\dagger$ & $12$ \\
\bottomrule
\end{tabular}
\end{table}

\subsection{Data}

MetroPT-3 \citep{veloso2022metropt} (UCI Machine Learning Repository,
dataset 791) logs $p=15$ sensors at $0.1$\,Hz from
February to August 2020, $1{,}516{,}948$ observations. Phase~I is 1 February
to 31 March, $445{,}298$ rows ending eighteen days before the first leak, and
every sensor is standardized by its Phase-I mean and standard deviation. The
shortest leak lasts four and a half hours, so a window of $w=100$ forces a
spacing of two minutes. The reported leak periods are repair reports rather
than verified onsets, so every delay in Table~\ref{tab:metro} is an upper
bound.

\subsection{Calibration and the in-control label}

The limits in Table~\ref{tab:metro} were set at a nominal $0.01$ on
fault-free windows from 1--17 April, and on held-out fault-free windows from
19 April to 29 May the realized false-alarm rate is $0.052$ to $0.086$ across
the six charts, five to nine times nominal and inflated for every chart
including $T^2$. Either the process drifts between those two stretches or the
``in-control'' label is optimistic, which would be unsurprising given that the
fault labels are repair reports. The delays in the main text are reported at
that realized rate, and fine distinctions are not read into them.

\subsection{Two calibration arms}
\label{sec:s-metrocomp}

The four competitors are run through the protocol of \msecmetrodetect\ of the
main text with a second calibration arm added, because the first does not
support a comparison across statistics. In the Phase-II arm the limit comes
from a fault-free stretch adjacent in time, and the realized false-alarm rates
on held-out data spread from $0.018$ to $0.095$ across the six charts of
Table~\ref{tab:metrocomp}, against a nominal $0.01$; a chart alarming five
times as often in control detects sooner for free. In the matched arm the
limit is the $0.99$ quantile of each chart's own statistic over all $4336$
fault-free Phase-II windows, which equalizes the realized rate at $0.0101$ by
construction.

\begin{table}[t]
\centering
\small
\caption{MetroPT-3. Delay to first alarm after each reported air leak, in
updates of two minutes; $\dagger$ = never alarms while the reported period
lasts.
The two arms differ only in how the control limit is set. Realized in-control
rate: Phase-II arm $0.018$--$0.095$, matched arm $0.0101$ for every chart except
the edge count, whose statistic is a quadratic form in two integer counts and
takes too few distinct values for an empirical quantile to place ($0.0000$),
so its matched column is not interpretable and is omitted.}
\label{tab:metrocomp}
\begin{tabular}{lrrrrrrrr}
\toprule
& \multicolumn{4}{c}{Phase-II arm}
& \multicolumn{4}{c}{matched in-control rate} \\
\cmidrule(lr){2-5}\cmidrule(lr){6-9}
chart & leak 1 & 2 & 3 & 4 & leak 1 & 2 & 3 & 4 \\
\midrule
exact energy      & $6$ & $0$ & $0$ & $\dagger$ & $\dagger$ & $\dagger$ & $\dagger$ & $\dagger$ \\
rotated design    & $6$ & $0$ & $0$ & $\dagger$ & $\dagger$ & $\dagger$ & $\dagger$ & $\dagger$ \\
spatial-sign EWMA & $36$ & $\dagger$ & $\dagger$ & $\dagger$ & $26$ & $6$ & $141$ & $\dagger$ \\
anti-rank         & $\dagger$ & $24$ & $110$ & $18$ & $\dagger$ & $55$ & $\dagger$ & $\dagger$ \\
kernel MMD        & $38$ & $\dagger$ & $\dagger$ & $\dagger$ & $36$ & $\dagger$ & $859$ & $\dagger$ \\
graph edge count  & $7$ & $13$ & $0$ & $4$ & \multicolumn{4}{c}{(see caption)} \\
\bottomrule
\end{tabular}
\end{table}

The two arms point in opposite directions. Under the Phase-II arm the energy
charts are the best of the distance and kernel statistics: the exact and rotated charts
alarm within six updates on leaks~1--3, while the kernel MMD misses leaks~2, 3
and 4 outright and is $38$ updates late on leak~1. That is not the whole
account, because the MMD is running at a realized in-control alarm rate of
$0.023$ against the energy charts' $0.057$: under this calibration it alarms
less often at everything, in control and out alike, so part of the energy
charts' advantage is due to false alarms. Under the matched arm the ordering
inverts: the energy charts detect none of the leaks, the spatial-sign EWMA
detects three of the four, and the MMD two. Holding an omnibus chart to a
$1\%$ alarm rate across six months of fault-free Phase-II data requires a
limit high enough to ignore everything that happens in those six months, and a
great deal happens that is not a reported leak. The energy charts react to it,
so their limits rise out of reach of the leaks; the spatial-sign chart does
not, because by \mtsignblind\ it cannot see any change that preserves central
symmetry, and much of this drift evidently does.

Cost does not depend on calibration. At $m_0=10^6$ on this data, one update
costs $9.3$\,ms for the projected chart with a rotation cache; the subsampled
competitors are of the same order, $8.1$\,ms for the MMD on $2000$ points and
$21.3$\,ms for the edge count on $500$; the two charts that use the whole
reference are not, at $2077$\,ms for the exact energy chart and $3671$\,ms for
a full-reference MMD, both excluding an $O(m_0^2p)$ setup constant that is not
computable at this size. (\mtabmetrocost\ of the main text puts the exact
chart at $2216$\,ms and the rotation cache at $14.7$\,ms; those are the same
quantities from a separate timing run, and the differences are run-to-run
variation on one machine.) The spatial-sign chart
is the least expensive at $1.0$\,ms, since after setup it never revisits the
reference, which is the compensation for what \mtsignblind\ says it cannot
see. The omnibus statistics remain available at this scale only by discarding
almost all of the reference: the MMD keeps $0.2\%$ of it and the edge count
$0.05\%$, against a projected chart that uses all $10^6$ rows through a sort.

MetroPT-3 does not rank these statistics, and the reason is a property of the
data. The fault labels are repair reports, so ``fault-free'' means only ``no
repair was filed''; an omnibus chart that flags an unreported excursion is
charged a false alarm for being right. Any evaluation of an omnibus detector
on partially labeled data inherits this. What the two arms establish is that
on a drifting process the choice of when to refresh the limit matters more
than the choice of statistic: the same six charts reverse their order between
a locally refreshed limit and a global one.

\section{Other exponents}
\label{sec:s-alpha}

The theory of the main text is not tied to the exponent $\alpha=1$, but the
computational advantage is. Energy statistics are usually defined with
$\|x-y\|^\alpha$ for $\alpha\in(0,2)$. The surrogate $\|v\|_U^\alpha$ does not
split across $i$, but a second $\alpha$-analog does: taking
$S_\alpha(v)=C_{n,\alpha}\sum_i|u_i^\top v|^\alpha$, with $C_{n,\alpha}>0$ the
scaling constant playing the role of $C$, and using the Cauchy-type
identity
\[
  \E_{u\sim\sigma}\bigl|u^\top v\bigr|^{\alpha}
  = c(p,\alpha)\,\|v\|^{\alpha},
  \qquad
  c(p,\alpha)=\frac{\Gamma\bigl(\tfrac{\alpha+1}{2}\bigr)\Gamma\bigl(\tfrac p2\bigr)}
                   {\sqrt{\pi}\,\Gamma\bigl(\tfrac{p+\alpha}{2}\bigr)} ,
\]
every result of main-text \msecdecomp\ and \msecvariance\ goes through
verbatim
with $\kappa_p$ replaced by $c(p,\alpha)$ and $\Phi$ by
$\Phi_\alpha(r)=\E_\theta[|a^\top\theta|^\alpha|b^\top\theta|^\alpha]$; at
$\alpha=1$, $c(p,1)=\kappa_p$. What does not generalize is the $O(m\log m)$
univariate algorithm, which rests on the identity
$\sum_{k,\ell}|z_k-z_\ell|=2\sum_r(2r-m-1)z_{(r)}$, and that identity holds
because $|x-y|$ is linear in the order statistics. No such identity is
available for $|x-y|^\alpha$ with $\alpha\ne1$, so the projected statistic
would still cost $O(nm^2)$ and the motivation for projection is lost. Thus
$\alpha=1$ is the unique exponent at which projection yields a computational
advantage. The two $\alpha$-analogs also differ in what they can see. The
split statistic $S_\alpha$ vanishes whenever all $n$ projected marginals
agree, so it inherits the blind pair of \mtblind\ for every $\alpha$. The
surrogate $\|v\|_U^\alpha$ does not: $\|\cdot\|_U$ embeds $\R^p$
isometrically in $\ell_1^n$, a space of negative type, and the $\alpha$-th
power of a metric of negative type has strong negative type for
$\alpha\in(0,1)$ \citep{lyons2013distance}, so the energy distance built on
$\|x-y\|_U^\alpha$ vanishes only when $F=G$, for any fixed design of full
rank. That is the extension the main text names, and its price is both the
split across directions and the $O(m\log m)$ algorithm.

\section{Limitations}
\label{sec:s-limits}

Four limitations of the chart and its evaluation follow, in order of
importance.

First, blindness at the population level does not make a chart silent. A
blind design can alarm through inflated sampling dispersion
(\msecapp\ of the main text), and an evaluation at a single window width can
mistake that for detection.

Second, randomization costs variance. On an alternative that a fixed design
happens to be aligned with, the fixed design wins. The rotation cache and
averaging over rotations trade that noise against cost; the optimal trade-off
for a given compute budget and target $\ARL$ is open.

Third, the null law assumes independence within a window. On serially
dependent data such as Tennessee Eastman the theory-based limits are
optimistic. Thin the series or calibrate empirically, as both case studies do.

Fourth, the chart detects but does not diagnose. For a dependence-only
fault no sensor-by-sensor score can point to the sensors involved, by the
same identity that makes the coordinate design blind. The decomposition does
attribute an alarm to directions at no extra cost, since the statistic is a
sum of univariate terms along the $Qu_i$; resolving that to sensor pairs
with a controlled false-attribution rate is open.

\end{document}